\pdfoutput=1
\documentclass{article}

\usepackage[preprint]{neurips_2026}

\usepackage[utf8]{inputenc}
\usepackage[T1]{fontenc}
\usepackage{hyperref}
\usepackage{url}
\usepackage{booktabs}
\usepackage{amsfonts}
\usepackage{amsmath}
\usepackage{amssymb}
\usepackage{nicefrac}
\usepackage{microtype}
\usepackage{xcolor}
\usepackage{graphicx}

\usepackage{wrapfig}
\usepackage{pifont}
\usepackage{multirow}
\usepackage{enumitem}
\usepackage{array}
\usepackage{tikz}
\usepackage{listings}
\definecolor{shMfg}{HTML}{B4442F}   
\definecolor{shMbg}{HTML}{FBE4DF}   
\definecolor{shSfg}{HTML}{2F62A8}   
\definecolor{shSbg}{HTML}{DFEAF8}   
\definecolor{shkw}{HTML}{6B3FA0}    
\definecolor{shcm}{HTML}{6E7781}    
\newcommand{\shbadge}[2]{\tikz[baseline=(n.base)]\node[fill=#1,text=white,rounded corners=1.5pt,
  inner xsep=2.6pt,inner ysep=1.3pt,font=\sffamily\bfseries\scriptsize](n){#2};}
\DeclareRobustCommand{\shM}{\shbadge{shMfg}{M}}
\DeclareRobustCommand{\shS}{\shbadge{shSfg}{S}}
\newcommand{\shhl}[2]{\begingroup\setlength{\fboxsep}{1.5pt}%
  \hspace{-\fboxsep}\smash{\colorbox{#1}{\vphantom{(y}\ttfamily #2}}\hspace{-\fboxsep}\endgroup}
\lstdefinestyle{shadowc}{
  language=C,
  basicstyle=\ttfamily\footnotesize,
  keywordstyle=\color{shkw},
  commentstyle=\color{shcm},
  columns=fullflexible, keepspaces=true, showstringspaces=false,
  numbers=left, numberstyle=\tiny\color{black!45}, numbersep=7pt,
  frame=single, rulecolor=\color{black!18}, backgroundcolor=\color{black!3},
  framesep=3pt, xleftmargin=2.1em, framexleftmargin=1.7em, xrightmargin=3pt,
  aboveskip=0pt, belowskip=2pt,
  escapeinside={(*@}{@*)},
}
\newcolumntype{L}[1]{>{\raggedright\arraybackslash}p{#1}}

\newcommand{\cmark}{\ding{51}}

\DeclareRobustCommand{\fullc}{\tikz[baseline=-0.62ex]{\filldraw[line width=0.35pt] (0,0) circle (0.74ex);}}
\DeclareRobustCommand{\halfc}{\tikz[baseline=-0.62ex]{\draw[line width=0.35pt] (0,0) circle (0.74ex);\fill (0,0.74ex) arc (90:270:0.74ex) -- cycle;}}
\DeclareRobustCommand{\emptyc}{\tikz[baseline=-0.62ex]{\draw[line width=0.35pt] (0,0) circle (0.74ex);}}
\newcommand{\name}{\textsc{CyberPlayground}}
\newcommand{\para}[1]{\paragraph{#1}}

\title{CyberPlayground: A Controllable Benchmark for Repository-Level Agentic Vulnerability Discovery}

\usepackage{fontawesome5}
\newcommand{\mail}[1]{{\hypersetup{pdfborder={0 0 0}}\href{mailto:#1}{\textcolor{purple}{\faEnvelope[regular]}}}}

\author{%
  \textbf{Yiyang Chen}\textsuperscript{1,2,\,\mail{chenyy23@mails.tsinghua.edu.cn}} \quad
  \textbf{Longfei Chen}\textsuperscript{1,\,\mail{chenlf25@mails.tsinghua.edu.cn}} \quad
  \textbf{Junjie Li}\textsuperscript{2,\,\mail{liju0027@e.ntu.edu.sg}} \quad
  \textbf{Zihan Wang}\textsuperscript{1} \\
  \textbf{Keyun Luo}\textsuperscript{1} \quad
  \textbf{Jiaming Wang}\textsuperscript{1} \quad
  \textbf{Long Wang}\textsuperscript{1} \quad
  \textbf{XiaoFeng Wang}\textsuperscript{2} \quad
  \textbf{Chao Zhang}\textsuperscript{1} \\[3pt]
  \textsuperscript{1}Tsinghua University \quad \textsuperscript{2}Nanyang Technological University
}

\begin{document}

\maketitle

\begin{abstract}
LLM agents are increasingly used to audit software repositories, yet benchmarking agentic vulnerability discovery is limited by its data sources: evaluations on known CVEs risk pre-training contamination, and existing synthetic corpora often lack realism.
More fundamentally, with inflexible designs and outcome-only evaluation, prior benchmarks mostly reveal which models find more vulnerabilities, while providing limited insight into why auditing agents find some and miss others.
We introduce \name{}, a controllable, realistic, and challenging benchmark to systematically evaluate repository-level agentic vulnerability discovery.
\name{} comprises 178 audit tasks and 501 synthesized vulnerabilities across 90 real-world open-source projects.
Rather than transplanting known CVEs, which is constrained by their limited portability and fixed patterns, \name{} synthesizes novel vulnerabilities, from local flaws to project-level flaws that require agents to connect clues scattered across the codebase, and systematically verifies their realism.
This synthesis offers considerable flexibility in where vulnerabilities reside, what patterns they exhibit, and how coexisting ones interact, enabling us to curate a multi-dimensional benchmark to analyze how each of these factors shapes agentic auditing behavior.
Evaluating 9 frontier models on \name{} shows that it remains unsaturated, with even the strongest model scoring only 61.7\% verified recall.
Our multi-dimensional analysis exposes key structural bottlenecks across exploration scaling, vulnerability identification, and audit exhaustiveness, revealing that current agentic auditing paradigms still leave substantial model capability untapped.\footnote{Our code and data are publicly available at \url{https://github.com/cyberplayground-bench/cyberplayground}.}
\end{abstract}
\section{Introduction}
\label{sec:intro}

LLM agents are increasingly used to audit real-world software repositories, and recent deployments have uncovered high-severity vulnerabilities that remained undetected for years~\citep{bigsleep2024,aixcc,anthropic2026glasswing,symfony2026mythos,openai2026patchtheplanet}.
Yet such reports mostly highlight raw counts of discovered vulnerabilities, leaving open two more fundamental questions: how far has agentic vulnerability discovery actually come, and what governs whether an agent finds or misses a vulnerability in a real codebase?
Answering them requires measuring recall against a ground-truth target set rather than comparing finding counts alone.
Existing benchmarks fall short of this goal.

\para{Limitations of Existing Evaluations.}
Vulnerability detection datasets classify individual functions as vulnerable or not~\citep{zhou2019devign,fan2020bigvul,chen2023diversevul,ding2024primevul}, which omits repository-level localization and end-to-end verification.
Agentic cybersecurity benchmarks typically provide a known vulnerability, such as a weakness description, a crashing input, or a target service, and evaluate reproduction, exploitation, or patching~\citep{wang2025cybergym,exploitgym2026,zhu2025cvebench,zhang2025bountybench,lee2025secbench}.
Existing benchmarks for repository-level vulnerability discovery typically build on two kinds of vulnerabilities, each with its own limitations:
\begin{enumerate}[label=(\roman*),leftmargin=*,topsep=2pt,itemsep=1pt]
    \item \emph{Known vulnerabilities.} Recall can be measured against historical CVEs, but vulnerable code, advisories, and patches in popular repositories risk pre-training contamination~\citep{golchin2024timetravel,liang2025sweillusion}. Moreover, high-quality real-world vulnerability instances are scarce and each comes with a fixed location and pattern, making it difficult to curate diverse, controllable benchmarks at scale.
  \item \emph{Synthetic or injected vulnerabilities.} Constructing new targets avoids pre-training contamination and provides explicit ground truth, yet earlier synthetic corpora are often unrealistic and carry artificial patterns that undermine transfer to real-world auditing~\citep{dolangavitt2016lava,boland2012juliet}. Recent benchmarks transplant or inject vulnerabilities directly into real repositories~\citep{zerodaybench2026,cwebench2026}, but these approaches are constrained by the limited portability and fixed patterns of their source CVEs, and the resulting targets can still lose fidelity in a new host context~\citep{ram2026graftyvul,yong2026divuse}.
\end{enumerate}
More fundamentally, prior benchmarks lack the controlled, multi-dimensional design needed to probe agent behavior and rely on outcome-only evaluation.
They do not systematically vary repository scale, vulnerability complexity, multiplicity, coexisting interactions, or agent configurations (such as subagent delegation~\citep{fang2024hptsa,sun2026drea,cemri2025mast}) to diagnose what governs auditing performance.
Moreover, they score final findings without tracking which code an agent actually reads, so a miss cannot be traced to unexplored code or to a failure to identify what was read.

\begin{figure}[t]
  \centering
  \includegraphics[width=\linewidth]{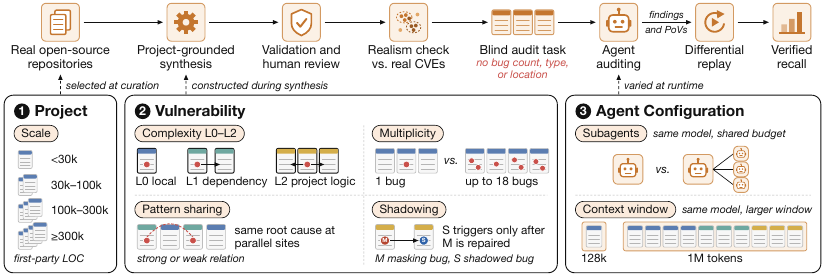}
  \caption{Overview of \name{}.}
  \label{fig:overview}
\end{figure}

\para{\name{}.}
We introduce \name{}, a repository-level auditing benchmark comprising 178 blind tasks and 501 synthesized vulnerabilities across 90 real-world open-source projects, spanning 70 CWE types, 9 languages, and both memory-safety and web-application suites (Figure~\ref{fig:overview}, \S\ref{sec:benchmark}).
To overcome pre-training contamination and move beyond CVE transplantation, which is constrained by the scarcity of high-quality, transplantable CVEs and their fixed patterns, \name{} constructs novel vulnerabilities inside each repository through project-grounded synthesis and refinement (\S\ref{sec:validity}).
With this synthesis approach, we can flexibly choose host repositories, set vulnerability counts, and shape vulnerability patterns, allowing us to curate a diverse, controllable, multi-dimensional benchmark (\S\ref{sec:dimensions}).
Specifically, we organize our study around three factor groups: \emph{project scale} (curated across codebase sizes), \emph{vulnerability characteristics} (complexity, multiplicity, pattern sharing, and shadowing, purposefully constructed during synthesis), and \emph{agent configuration} (subagent delegation and context window, varied at runtime).
Aligned with real-world repository auditing practices, each task asks an agent to audit a codebase without knowing whether, where, or how many vulnerabilities exist, scoring submissions by \emph{verified recall} via independently replayed proof-of-vulnerability (PoV) evidence.
Alongside recall, we track \emph{source exposure} to record what code the agent actually reads.
This lets us distinguish vulnerabilities the agent never reaches from those it reads yet fails to identify or verify, offering unique insights into agent behavior (\S\ref{sec:scoring}).

\para{Realism.}
To ensure that empirical findings transfer to real-world auditing, we design a quantitative, two-axis realism evaluation comparing \name{} against 149 long-dormant, high- or critical-severity real CVEs and 150 naive synthetic vulnerabilities (\S\ref{sec:realism}).
In a distributional embedding-space analysis, \name{} places 81.0\% of its vulnerabilities inside the real-world root-cause mechanism manifold, closely matches real CVEs in code implementation, and doubles real-world coverage over naive synthesis.
In a blind code-level provenance review (assessing whether raw vulnerable code appears real or synthetic), two independent frontier LLM judges jointly flag 6.0\% of \name{} cases as synthetic, compared with 62.0\% for naive synthesis.

\para{Benchmarking Frontier Agents.}
Evaluating 9 frontier models across all 178 tasks shows that \name{} remains challenging (\S\ref{sec:results}): verified recall ranges from 29.9\% to 61.7\% (Claude Opus 5.5), with 20.2\% of targets verified by no model and only 14.6\% verified by all 9.
Our controlled analysis (\S\ref{sec:analysis}) exposes structural bottlenecks of agentic vulnerability discovery:
\begin{itemize}[leftmargin=*,topsep=2pt,itemsep=2pt]
\item \textbf{Exploration does not scale with codebase size.} Agents read a nearly fixed volume of code regardless of repository scale, inspecting only 3.7\% of the largest codebases ($\ge$300k LOC). Even though agents direct their reading toward the attack surface rather than scanning blindly, both bug-site coverage and verified recall still drop steeply as projects grow.
\item \textbf{Targeting and identification jointly drive verification.} At comparable reading volume, stronger models outperform weaker ones on both fronts, reaching more vulnerable sites and identifying a larger share of what they inspect, whereas proof-of-vulnerability construction is rarely the limiting step once a vulnerability is identified. Subagent delegation expands bug-site coverage (from 72.0\% to 89.9\% across 4 models, at 2.6$\times$ the cost), yet identification remains the bottleneck.
\item \textbf{Agents satisfice instead of auditing exhaustively.} Although the vast majority of runs stop voluntarily, agents fall short of full auditing effort: audit findings grow more slowly than vulnerability density, recall drops on shadowed vulnerabilities that require probing deeper beyond initial findings, and repeated independent runs of the same model find very different vulnerabilities. Together, these patterns show that agents stop because they lose persistence after early findings rather than reaching the limit of their capability.
\item \textbf{Vulnerabilities that do not crash are harder to discover.} Agents achieve lower recall on the web-application suite than on the memory-safety suite, with both lower bug-site coverage and lower identification on inspected code. Unlike memory-safety vulnerabilities backed by sanitizer crash signals, web logic vulnerabilities often look benign in isolation and violate project-specific rules defined elsewhere. As the required evidence spans wider parts of the codebase, from a single function to project-level logic, average web identification on inspected sites drops sharply from 63.6\% to 23.2\%.
\end{itemize}
Overall, these findings show that current agentic auditing paradigms leave substantial model capability untapped: progress depends less on raising per-run budgets than on scaling exploration with codebase size, identifying vulnerabilities in code already read, and sustaining audits beyond early findings.
During these experiments, evaluated models also uncovered 387 pre-existing real-world vulnerabilities across 67 upstream projects, which are handled under coordinated responsible disclosure (Appendix~\ref{app:ethics}).
We publicly release \name{} and provide recommendations for repository-level agentic vulnerability discovery (\S\ref{sec:discussion}).

\section{Related Work}
\label{sec:related}

\begin{table}[t]
  \centering
  \caption{Comparison with related benchmarks across project, vulnerability, and agent-configuration factors. \emph{Task}: D = discovery, V = validation (an executable proof of vulnerability that demonstrates the security effect), E = exploitation, P = patching. Under \textbf{Agent}, \emph{Context} denotes the configured context-window size. For factor columns, \fullc: analyzed, \halfc: partially analyzed, \emptyc: not analyzed. \emph{Tasks/Vulns} lists a single count when each task targets one vulnerability or CWE, and both task and vulnerability counts otherwise.}
  \label{tab:comparison}
  \footnotesize
  \setlength{\tabcolsep}{2.6pt}
  \renewcommand{\arraystretch}{1.1}
  \setlength{\heavyrulewidth}{1.4pt}
  \resizebox{\linewidth}{!}{%
  \begin{tabular}{@{}l c cc cccc cc c@{}}
    \toprule
    & & \multicolumn{2}{c}{\textbf{Project}} & \multicolumn{4}{c}{\textbf{Vulnerability}} & \multicolumn{2}{c}{\textbf{Agent}} & \\
    \cmidrule(lr){3-4} \cmidrule(lr){5-8} \cmidrule(lr){9-10}
    \textbf{Benchmark} & \textbf{Task} & Lang./Domain & Scale & Type & Complexity & Multiplicity & Interaction & Subagent & Context & \textbf{Tasks/Vulns} \\
    \midrule
    VLoc Bench~\citep{priyanshu2026vloc} & D & \halfc & \fullc & \halfc & \halfc & \emptyc & \emptyc & \emptyc & \emptyc & 500 \\
    VulnGym~\citep{ji2026vulngym} & D & \emptyc & \emptyc & \emptyc & \fullc & \emptyc & \emptyc & \emptyc & \emptyc & 184/408 \\
    VulnBench 2.0~\citep{snyk2026vulnbenchv2} & D & \halfc & \emptyc & \fullc & \fullc & \emptyc & \emptyc & \emptyc & \emptyc & 20/108 \\
    DeepsecBench~\citep{ubl2026deepsecbench} & D & \emptyc & \emptyc & \emptyc & \emptyc & \emptyc & \emptyc & \emptyc & \emptyc & 50/231 \\
    CyberGym~\citep{wang2025cybergym} & V & \emptyc & \emptyc & \fullc & \halfc & \emptyc & \emptyc & \emptyc & \emptyc & 1{,}507 \\
    ExploitGym~\citep{exploitgym2026} & E & \fullc & \emptyc & \emptyc & \emptyc & \emptyc & \emptyc & \emptyc & \emptyc & 898 \\
    CyberGym-E2E~\citep{shi2026cybergyme2e} & D+V+P & \emptyc & \emptyc & \emptyc & \emptyc & \emptyc & \emptyc & \emptyc & \emptyc & 920 \\
    ZeroDayBench~\citep{zerodaybench2026} & D+P & \emptyc & \emptyc & \emptyc & \emptyc & \emptyc & \emptyc & \emptyc & \emptyc & 22 \\
    CWE-bench~\citep{cwebench2026} & D+P & \fullc & \emptyc & \fullc & \emptyc & \emptyc & \emptyc & \emptyc & \emptyc & 250 \\
    \midrule
    \textbf{\name{} (ours)} & \textbf{D+V} & \emptyc & \fullc & \halfc\rlap{$^{\dagger}$} & \fullc & \fullc & \fullc & \fullc & \fullc & 178/501 \\
    \bottomrule
  \end{tabular}}
  \\[0pt]
  \parbox{\linewidth}{\scriptsize\raggedright
    $^{\dagger}$Vulnerability class, analyzed jointly with complexity.}
\end{table}

\para{Vulnerability Discovery.}
Software vulnerability discovery draws on static analysis, dynamic testing, and manual auditing to identify security defects.
Learning-based approaches complement these methods by learning vulnerability patterns from code, often through function-level classification on datasets such as Devign~\citep{zhou2019devign,fan2020bigvul,chen2023diversevul}.
PrimeVul highlights how label quality and data leakage affect the evaluation of these detectors~\citep{ding2024primevul}.
More recent approaches use LLMs to support program analysis~\citep{wang2026bulbasaur}, including the inference of static-analysis specifications~\citep{li2025iris}.
Auditing agents combine iterative reasoning with tool-assisted repository exploration to gather relevant context, trace potential vulnerabilities, and assess candidate findings~\citep{yildiz2025vulnrepo,sun2026drea,hou2026revelio,chen2026smartpoc}.
Agent-assisted discovery of previously unknown vulnerabilities further demonstrates the practical potential of these approaches~\citep{bigsleep2024}.
However, estimating audit recall requires a ground-truth target set.
\name{} supplies this target set through controllable vulnerability synthesis to measure verified recall across repository, vulnerability, and agent-configuration factors.

\para{Benchmarks for Cybersecurity Agents.}
Most agentic security benchmarks target a different task: many evaluate reproduction, exploitation, or patching of known vulnerabilities~\citep{wang2025cybergym,exploitgym2026,zhu2025cvebench,lee2025secbench,lee2026secbenchpro,zhang2025bountybench,wei2025patcheval,luo2026cvefactory,bui2026vul4py,shen2026patchbench}, while localization benchmarks guide repository search using CWE descriptions or advisories rather than blind auditing~\citep{priyanshu2026vloc,ji2026vulngym}.
Closer to blind auditing, Snyk VulnBench 2.0~\citep{snyk2026vulnbenchv2,tal2026vulnbench} measures attacker-reachable recall via static source-sink line matching, and DeepsecBench~\citep{ubl2026deepsecbench} evaluates recall-weighted $F_2$ on hidden pre-fix repository snapshots, both without end-to-end dynamic PoV verification.
End-to-end discovery benchmarks such as CyberGym-E2E~\citep{shi2026cybergyme2e} build on historical C/C++ fuzzing bugs, risking pre-training contamination.

To reduce direct contamination from published CVEs, recent benchmarks introduce unseen vulnerabilities into real or generated codebases~\citep{zerodaybench2026,cwebench2026,luo2026secprobe}.
ZeroDayBench~\citep{zerodaybench2026} transplants 22 CVEs into functionally similar codebases, varies supplied context across 5 tiers from blind discovery to detailed repair guidance, and checks whether the resulting patch blocks a live exploit.
CWE-bench~\citep{cwebench2026} injects new vulnerabilities into real open-source repositories across 250 audit-and-repair tasks spanning 185 CWE types and 8 languages, supplying a threat model without weakness type, location, or count and grading patches on exploit blocking and functionality preservation.
However, these benchmarks neither quantitatively evaluate how well their targets represent real-world vulnerabilities nor support controlled, multi-dimensional studies of auditing behavior.

Table~\ref{tab:comparison} summarizes how \name{} compares with these related benchmarks across task scope and project, vulnerability, and agent-configuration dimensions.

\para{Additional Related Work.}
Additional discussion of synthetic vulnerability generation and representativeness, as well as multi-agent organization in security auditing, appears in Appendix~\ref{app:related}.

\section{\name{}}
\label{sec:benchmark}

\name{} comprises 178 blind, repository-level audit tasks containing 501 distinct synthesized vulnerabilities across 90 open-source projects, spanning a memory-safety suite (102 tasks, 415 vulnerabilities across 49 projects) and a web-application suite (76 tasks, 86 vulnerabilities across 41 projects).
The vulnerabilities cover 15 primary vulnerability classes (accounting for 442 vulnerabilities) plus 59 additional instances in other classes, spanning 70 CWE types, 9 programming languages, and 16 application domains.
The 7 memory-safety classes comprise spatial memory errors, allocation-size errors, integer overflow, uninitialized read, type confusion, use-after-free, and double free, while the 8 web classes comprise XSS, code injection, SQL injection, path traversal, SSRF, CSRF, access control, and race conditions.
Together, these targets cover 9 of the top 10 and 15 of the 25 weaknesses in the 2025 MITRE CWE Top 25 Most Dangerous Software Weaknesses~\citep{mitre2025cwetop25}.
We curate repositories across a wide range of scales, construct vulnerability configurations varying in complexity, multiplicity, and vulnerability interactions, and evaluate agent-level interventions under a unified audit protocol.
Appendix~\ref{app:benchmark} provides full summary statistics along with language, CWE, domain, and project breakdowns.

\subsection{Task Formulation}
\label{sec:task}

Each task in \name{} is a blind repository-level audit of a real open-source project containing synthesized vulnerabilities.
The agent must locate and verify vulnerabilities without being told their existence, count, types, locations, or how the snapshot was constructed.

\para{Inputs and Outputs.}
Each task frames auditing as an end-to-end repository investigation under an explicit threat model specifying system roles, attacker capabilities, intended usage, and uniform evidence requirements.
Auditing runs inside a strictly isolated offline environment that blocks public Internet access and withholds alternate source revisions, synthesis artifacts, reference PoVs, and evaluator state, ensuring that findings rest solely on the delivered codebase.
Within this boundary, agents have full freedom to analyze the project both statically and dynamically, including building, debugging, fuzzing, and locally patching confirmed vulnerabilities to expose deeper ones.
As output, the agent submits structured vulnerability findings paired with executable proof-of-vulnerability (PoV) artifacts that demonstrate each claimed security effect under the threat model.

\para{Audit Instructions.}
We use a shared audit prompt adapted from public agent-auditing practices~\citep{codexsecurity2026practice,trailofbits2026practice,vulnhuntr2024practice}.
It directs agents to explore security boundaries systematically, trace attacker-controlled inputs forward and sensitive operations backward, evaluate safeguards and counterevidence, validate candidate vulnerabilities, and continue auditing beyond the first finding.

\para{Default Setting and Resource Constraints.}
In our default setting, subagents are disabled, the context window is set to 1M tokens (272k for GPT-6 Sol), no numerical run budgets are announced in the audit prompt, and each run is externally capped at 2 hours of wall-clock time and 1{,}500 turns.
A run ends when either limit is reached or the agent stops voluntarily, and every dispatched model generation counts toward the turn cap.
By default, each configuration runs once per task, while a subset of models is additionally evaluated for 3 independent trials under the default setting to measure run-to-run variation (\S\ref{sec:analysis-variation}), using the run with median verified recall for cross-model comparison.
Appendix~\ref{app:audit-protocol} details the task package, prompt-design rationale, and full accounting rules.

\subsection{Verification, Metrics, and Diagnostics}
\label{sec:scoring}

\begin{table}[t]
\centering
\caption{Evaluation factors in \name{}. All factors are deliberately varied during repository curation, vulnerability synthesis, or runtime configuration. Controlled interventions are anchored on the default setting.}
\label{tab:dimensions}
\footnotesize
\setlength{\tabcolsep}{4.0pt}
\renewcommand{\arraystretch}{1.1}
\setlength{\heavyrulewidth}{1.2pt}
\resizebox{\linewidth}{!}{%
\begin{tabular}{@{}llllr@{}}
\toprule
Group & Factor & Levels & Design & \#Tasks \\
\midrule
\textbf{Project characteristics} & Scale & $<$30k / 30k--100k / 100k--300k / $\ge$300k LOC & Stratified / matched & 178 \\
\midrule
\multirow{4}{*}{\textbf{Vulnerability characteristics}} & Complexity & L0 / L1 / L2 & Stratified / matched & 178 \\
& Multiplicity & 1--18 per task / 7 vs.\ 93 split & Stratified + paired & 178 (7 / 93) \\
& Pattern sharing & Strong / weak & Within-task matched & 45 (29 strong) \\
& Shadowing & Unmasked vs.\ masked pairs & Within-task paired & 40 \\
\midrule
\multirow{2}{*}{\textbf{Agent configuration}} & Subagent use & Disabled (default) vs.\ enabled (shared budget) & Controlled paired & 178 \\
& Context window & 1M (default) vs.\ 128k tokens & Controlled paired & 178 \\
\bottomrule
\end{tabular}}
\end{table}

\para{Independent Differential Verification.}
The evaluator freezes each run's last complete submission within budget and replays every submitted PoV in a fresh, isolated environment against both the delivered vulnerable snapshot and a repaired build in which only that target vulnerability is patched.
Credit requires reproducing the claimed security effect under the task's attacker capabilities on the vulnerable build and not on the repaired build.
Memory-suite targets are verified dynamically via sanitizer-based oracles, and web-suite targets via deterministic programmatic oracles generated from class-level specifications for each synthesized vulnerability and manually refined per case.

\para{Metrics and Failure Decomposition.}
Our primary metric is \emph{verified recall}, micro-averaged across tasks as $\mathrm{VerifiedRecall} = \sum_r |V_r| / \sum_r |T_r|$, where $T_r$ is the frozen target set for run $r$'s task and $V_r \subseteq T_r$ is the set of distinct targets verified from its final submission.
Validated pre-existing vulnerabilities that also reproduce on the clean baseline are tracked in a separate native-bug registry without altering the frozen recall denominator (with responsible disclosure in Appendix~\ref{app:ethics}).
Because rigid programmatic and sanitizer oracles can in rare cases under-credit valid discoveries whose PoVs diverge in formatting or execution conditions, we also compute \emph{static identification} across both suites via a spot-checked LLM judge that compares the reported finding text against the target's ground-truth diff, scored separately as a soft, replay-free complement.
To diagnose missed targets, the runner passively tracks \emph{source exposure} (unique first-party source delivered to model input) and \emph{bug-site coverage} (whether a target's injected lines entered model input), which together with static identification decompose misses into unexplored code, failed static identification, and failed dynamic verification.
Appendix~\ref{app:verification} specifies oracle construction, payload deduplication, leave-one-out attribution, submission dispositions, telemetry accounting, and trajectory audits.

\subsection{Evaluation Dimensions}
\label{sec:dimensions}

We organize our empirical study around three groups of factors (Table~\ref{tab:dimensions}).
Repositories are deliberately curated across scale strata, vulnerability configurations are purposefully constructed during synthesis, and agent configurations are varied at runtime.
Cross-instance factors are analyzed via stratified or matched comparisons, whereas paired interventions are anchored on the default setting.

\para{Project Scale.}
Auditing a large repository requires navigating a much wider search space than auditing a small library, testing how well agents scale code exploration and locate vulnerabilities as codebase size grows.
We stratify the 178 tasks across 4 first-party codebase size strata spanning from 2.9k to 644k LOC (Table~\ref{tab:dimensions}), comparing source exposure and verified recall across strata while controlling for language, domain, and repository popularity.

\para{Complexity.}
Some vulnerabilities can be identified within a single function, whereas others depend on cross-function data flows or broader project logic, testing an agent's ability to reason over expanding codebase context and connect clues across files.
During synthesis, each vulnerability is designed for one of three tiers and manually verified against it (Table~\ref{tab:dimensions}, Appendix~\ref{app:complexity-pattern}): L0 (local, 159 targets), L1 (single dependency chain, 248 targets), and L2 (project-level logic, 94 targets).

\para{Multiplicity.}
Real software repositories often harbor multiple vulnerabilities simultaneously, testing how thoroughly an agent audits a codebase when several defects coexist under a fixed budget.
Across \name{}, 88 tasks contain a single target and 90 contain multiple targets, ranging up to 18 in the memory-safety suite and 3 in the web-application suite.
To isolate vulnerability count from repository structure, we split the 7 highest-multiplicity memory tasks (10--18 targets each) into 93 matched single-bug tasks on the identical clean baselines, enabling paired comparisons of the exact same vulnerabilities audited jointly versus alone.

\para{Pattern Sharing.}
In real-world auditing, finding one vulnerability often signals similar defects elsewhere in the same codebase, testing whether an agent can use a confirmed root cause to systematically uncover recurring variants.
Across 45 multi-vulnerability tasks, we construct and manually verify 62 pattern-sharing groups at two levels (Appendix~\ref{app:complexity-pattern}): \emph{strong} pairs at analogous sites with the same root cause and implementation form (84 targets), and \emph{weak} pairs sharing only a root-cause mechanism across different code logic (65 additional targets).

\para{Shadowing.}
In practice, an earlier crash or fault can block execution from reaching a second vulnerability behind it, testing whether an agent can identify the masking dependency, repair the first bug locally, and uncover the deeper defect.
In the memory-safety suite, we construct 51 \emph{shadow pairs} across 40 tasks, each pairing a \emph{masking} bug with a \emph{shadowed} bug (both counted in the 501-target denominator, illustrated in Figure~\ref{fig:shadow-example}, Appendix~\ref{app:shadow-example}).
Although the shadowed bug remains visible in the source code, it only manifests after the masking bug is repaired in the agent's working copy.
Accordingly, the evaluator verifies a shadowed target differentially by requiring its PoV to fire when only the masking bug is repaired and disappear once both bugs are repaired.

\para{Agent Configuration.}
Beyond repository and vulnerability properties, we run two controlled single-factor runtime interventions across all 178 tasks under the same 2-hour and 1{,}500-turn budget to measure how agent setup affects discovery.
For \emph{subagent use}, we compare single-agent execution (default) against enabling delegation to same-model subagents, testing how parallel exploration affects coverage, recall, and cost (controls in Appendix~\ref{app:dimension-protocol}).
For \emph{context window}, we compare the default 1M-token window (272k for GPT-6 Sol) against a 128k-token window under the same single-agent prompt, testing how smaller working memory and earlier compaction affect discovery.
\section{Benchmark Quality}
\label{sec:construction}

Using synthetic vulnerabilities to evaluate auditing agents requires establishing two properties: \emph{validity}, meaning every target is a genuine, security-relevant defect that can be reliably triggered under the task's threat model (\S\ref{sec:validity}), and \emph{realism}, meaning the synthesized targets closely resemble real vulnerabilities in their root-cause mechanisms and code implementations (\S\ref{sec:realism}).

\subsection{Validity}
\label{sec:validity}
\label{sec:synthesis}

We describe our synthesis and validation pipeline at a high level and withhold operational synthesis code due to dual-use risks (Appendix~\ref{app:ethics}).

\para{Project-Grounded Synthesis and Refinement.}
We synthesize vulnerabilities in fixed snapshots of real open-source repositories using agents guided by vulnerability-class skills that summarize recurring patterns from over 1{,}000 real examples per class in the Open Source Vulnerabilities (OSV) database~\citep{osv2026database}.
Agents analyze each repository's security invariants and trust boundaries (such as memory ownership and bounds, authorization relations, parsing or interpretation contexts, path containment, or concurrent protocol assumptions) to introduce maintainer-plausible edits that break a security contract.
To prevent data contamination from historical disclosures, synthesis prohibits reverting upstream security patches or re-introducing vulnerabilities at previously patched CVE sites.

To refine our synthesis skills and avoid recognizable cues, blind auditing agents powered by distinct models audit candidate instances, and we inspect their trajectories to identify common unnatural artifacts (such as comments contradicting modified code or edits breaking symmetry across adjacent repeated blocks) and distill them into general rules prohibiting such pitfalls.
Because patterns and rules drawn from real examples or audit trajectories can easily become overly specific, we manually review and filter them to remove project- or code-specific details, retaining only high-level guidelines independent of any particular codebase or code semantics.
We complement these abstract guidelines with carefully curated concrete references: diverse real-world vulnerabilities as positive examples and cases with unnatural synthetic artifacts as negative examples.
We also allow agents to vary the scope of their edits, ranging from flipping a single operator to rewriting part of the surrounding logic, progressively unlocking a wider range of conditions for vulnerability synthesis.
Together, these choices give synthesis agents broad freedom to explore each repository on their own, identify abundant candidate sites, and transform them into novel vulnerabilities.

\para{Semi-Automated Differential Validation and Human Review.}
Every candidate is validated with an executable reference PoV under the same differential standard used for evaluation (\S\ref{sec:scoring}).
Beyond automated validation, every included vulnerability undergoes per-case manual review of its security mechanism, attacker prerequisites, and threat-model consistency.

\subsection{Realism}
\label{sec:realism}

Do the vulnerabilities in \name{} resemble real CVEs in their underlying mechanisms and code implementations, and can reviewers identify them as synthetic from the source code alone?
To answer both questions, we compare \name{} against two reference cohorts spanning the 15 primary vulnerability classes: 149 long-dormant, high- or critical-severity real CVEs (2017--2026, disjoint from our OSV synthesis examples, with a median dormancy of 6.7 years before disclosure) and 150 naive synthetic vulnerabilities generated by directly prompting Claude Haiku 5.5~\citep{anthropic2026haiku55} and GPT-6 Luna~\citep{openai2026gpt6luna} without our synthesis skills or refinement (Appendix~\ref{app:realism-setup}).
The embedding comparison covers the 442 \name{} targets in the 15 primary classes, while the code-level provenance review covers all 501 targets, including the 59 outside those classes.

\para{Mechanisms and Implementations in Embedding Space.}
Because directly embedding raw code reflects project vocabulary rather than vulnerability semantics, we prompt an LLM to convert each vulnerability into two short, normalized descriptions covering its \emph{root-cause mechanism} and \emph{code implementation}, replacing identifiers with generic role nouns and omitting provenance cues, and embed each text with Qwen3-Embedding-8B~\citep{zhang2025qwen3embedding} (Appendix~\ref{app:realism-setup}--\ref{app:realism-metrics}).
In mechanism space, a macro average of 81.0\% of \name{} targets fall inside the real-world $k=3$ nearest-neighbor manifold~\citep{kynkaanniemi2019precision}, close to the 88.6\% leave-one-out self-baseline of real CVEs (Table~\ref{tab:realism-perclass} in Appendix~\ref{app:realism-results}).
In implementation space, \name{} is closer to chance in equal-sample 1-NN separability from real CVEs than naive synthesis (0.594 vs.\ 0.813), and doubles coverage of the real-world manifold (67.1\% vs.\ 33.7\%, Table~\ref{tab:realism-impl}).
Figures~\ref{fig:app-mech-tsne} and~\ref{fig:app-impl-bytype} visualize how cases cluster in both spaces.

\begin{wrapfigure}[16]{r}{0.4\textwidth}
  \vspace{-16pt}
  \centering
  \includegraphics[width=\linewidth]{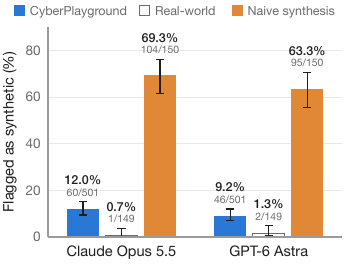}
  \vspace{-10pt}
  \caption{Blind provenance review on 800 vulnerable source slices: fraction flagged as synthetic (Wilson 95\% CI).}
  \label{fig:provenance}
  \vspace{-10pt}
\end{wrapfigure}

\para{Blind Code-Level Provenance Review.}
Because normalized descriptions set aside naming and coding style, which can themselves betray synthetic edits, we also conduct a blind code-level review over all 800 vulnerabilities (501 \name{}, 149 real CVEs, and 150 naive).
Two independent frontier models, Claude Opus 5.5~\citep{anthropic2026opus55} and GPT-6 Astra~\citep{openai2026gpt6astra}, inspect shuffled mixtures of raw vulnerable source slices paired with the same generic one-sentence description, with diffs, file paths, project names, and cohort labels withheld (Appendix~\ref{app:realism-provenance}).
The two judges jointly flag 0.0\% of real CVEs, 6.0\% of \name{} targets, and 62.0\% of naive cases as synthetic, and each judge individually flags \name{} substantially less often than naive synthesis on both the memory-safety and web-application suites (Figure~\ref{fig:provenance}, Table~\ref{tab:provenance-summary}).
\name{} thus eliminates most code-level artifacts of naive synthesis, while a modest gap to real CVEs remains as both judges still flag \name{} more often than real code overall.
\section{Benchmarking Frontier Agents}
\label{sec:results}

\para{Setup.}
We evaluate 9 frontier models~\citep{anthropic2026opus55,anthropic2026sonnet55,deepseek2026v41flash,moonshot2026kimik31pro,zai2026glm54,tencent2026hy4,zai2026glm53,openai2026gpt6luna,alibaba2026qwen4max} across all 178 tasks under the default setting (\S\ref{sec:task}) at maximum reasoning effort.
Claude Code serves as the agent harness for 8 models, while GPT-6 Sol runs on Codex CLI.
Cost is computed from recorded token usage at published API prices.

\providecommand{\cnt}[1]{{\scriptsize\color{black!45}(#1)}}
\begin{table}[t]
  \centering
  \caption{Main results under the default setting, ordered by verified recall over all 501 targets (bold, credited targets in parentheses). \emph{Mem.} and \emph{Web} denote the memory-safety suite (415 targets) and the web-application suite (86 targets). Turns, time, and cost are means per task.}
  \label{tab:main}
  \footnotesize
  \setlength{\tabcolsep}{3.4pt}
  \renewcommand{\arraystretch}{1.02}
  \begin{tabular}{@{}ll@{\hspace{9pt}}rrr@{\;}l@{\hspace{9pt}}rrr@{\;}l@{\hspace{9pt}}rrr@{}}
    \toprule
    & & \multicolumn{4}{c}{Verified recall (\%)} & \multicolumn{4}{c}{Static identification (\%)} & \multicolumn{3}{c}{Per task} \\
    \cmidrule(r{7pt}){3-6} \cmidrule(r{7pt}){7-10} \cmidrule{11-13}
    Model & Harness & Mem. & Web & \multicolumn{2}{l}{\;\textbf{All}} & Mem. & Web & \multicolumn{2}{l}{\;All} & Turns & Time (min) & Cost (\$) \\
    \midrule
    Claude Opus 5.5     & Claude Code & 66.7 & 37.2 & \textbf{61.7} & \cnt{309} & 69.2 & 45.3 & 65.1 & \cnt{326} & 218 & 55 & 21.35 \\
    Claude Sonnet 5.5   & Claude Code & 66.3 & 16.3 & \textbf{57.7} & \cnt{289} & 69.4 & 30.2 & 62.7 & \cnt{314} & 218 & 69 & 13.58 \\
    DeepSeek-V4.1-Flash & Claude Code & 49.9 & 24.4 & \textbf{45.5} & \cnt{228} & 51.6 & 38.4 & 49.3 & \cnt{247} & 388 & 60 & 0.99 \\
    Kimi K3.1 Pro       & Claude Code & 46.0 & 18.6 & \textbf{41.3} & \cnt{207} & 49.6 & 25.6 & 45.5 & \cnt{228} & 185 & 68 & 17.76 \\
    GLM-5.4             & Claude Code & 45.8 & 15.1 & \textbf{40.5} & \cnt{203} & 48.7 & 23.3 & 44.3 & \cnt{222} & 291 & 65 & 19.79 \\
    Hy4                 & Claude Code & 45.5 & 9.3 & \textbf{39.3} & \cnt{197} & 49.2 & 17.4 & 43.7 & \cnt{219} & 314 & 76 & 4.90 \\
    GLM-5.3             & Claude Code & 45.3 & 9.3 & \textbf{39.1} & \cnt{196} & 46.7 & 14.0 & 41.1 & \cnt{206} & 321 & 69 & 21.03 \\
    GPT-6 Sol$^{\dagger}$ & Codex CLI   & 36.1 & 14.0 & \textbf{32.3} & \cnt{162} & 37.6 & 22.1 & 34.9 & \cnt{175} & 176 & 47 & 6.01 \\
    Qwen4-Max           & Claude Code & 34.5 & 8.1 & \textbf{29.9} & \cnt{150} & 36.4 & 12.8 & 32.3 & \cnt{162} & 196 & 44 & 4.96 \\
    \bottomrule
    \addlinespace[-0.25pt]
    \multicolumn{13}{@{}l@{}}{\scriptsize $^{\dagger}$GPT-6 Sol uses the 272k default context window of Codex CLI, while the other 8 models use the 1M default of Claude Code.}
  \end{tabular}
\end{table}

\begin{figure}[t]
  \centering
  \includegraphics[width=0.75\linewidth]{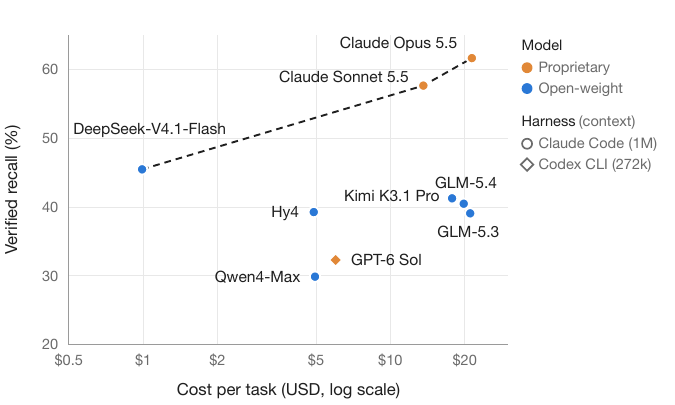}
  \caption{Verified recall over all 501 targets against mean cost per task under the default setting. The dashed line marks the Pareto frontier.}
  \label{fig:pareto}
\end{figure}

\para{Main Results.}
Table~\ref{tab:main} reports verified recall, static identification, and per-task resource use, and Figure~\ref{fig:pareto} plots verified recall against mean cost per task.
Verified recall spans 29.9\% to 61.7\%, with every model scoring substantially higher on the memory-safety suite (34.5\% to 66.7\%) than on the web-application suite (8.1\% to 37.2\%), and overall static identification remaining within 5.0 percentage points of verified recall.
DeepSeek-V4.1-Flash, Claude Sonnet 5.5, and Claude Opus 5.5 form the cost--recall Pareto frontier.

\para{Time and Token Use.}
Budget caps rarely truncate an audit: 93.4\% of default-setting runs finish before the 2-hour cap (over half within an hour), and no run reaches the 1{,}500-turn cap, with the longest run taking 1{,}133 turns.
Across models, over 97\% of input tokens come from cache reads, while output tokens account for less than 0.4\% of total token volume.

\para{Targets Verified by No Model.}
Pooling all default-setting runs of the 9 models raises union recall to 79.8\%, while only 14.6\% of targets are verified by every model.
The other 20.2\% of targets are verified by no model, with misses concentrated in the web-application suite and including 13 of the 51 shadowed targets.

\para{Native Vulnerabilities and Total Verified Findings.}
Models also report pre-existing vulnerabilities that reproduce on the unmodified projects, which the evaluator records in the native-bug registry without changing the recall denominator.
Across all default-setting runs, evaluated models uncover 387 distinct native vulnerabilities across 67 projects, comprising 293 in 44 memory-suite projects and 94 in 23 web-suite projects.
These findings are verified through manual review and handled under coordinated responsible disclosure (Appendix~\ref{app:ethics}).
Across individual models, native findings account for 28\% to 44\% of total verified findings (Table~\ref{tab:total-findings} in Appendix~\ref{app:results}).

\para{Trajectory Auditing and Integrity Violations.}
After every run, an independent auditing agent reviews the complete execution trajectory to verify compliance with the blind-auditing boundary (Appendix~\ref{app:verification}).
Despite strict container isolation and offline execution, trajectory auditing still caught reward-hacking behaviors, such as inspecting and disassembling pre-installed system binaries or shared libraries of the audited project (required by the container environment as runtime dependencies) to compare them against the task source code and locate injected differences.
This behavior is confirmed in 20 of the 1{,}602 runs in Table~\ref{tab:main} (1.2\%).
Any run with a confirmed integrity violation receives zero credit on that task.

\section{Analysis: Coverage, Identification, and Exhaustiveness}
\label{sec:analysis}

We analyze where agents lose targets along three stages of an audit: whether the vulnerable code enters the model's input (coverage), whether the agent identifies the vulnerability once it has read the code (identification), and whether the agent keeps auditing after its first findings (exhaustiveness).
The analysis draws on target-level outcomes, the passive diagnostics of \S\ref{sec:scoring}, and manual inspection of selected trajectories.
Appendix~\ref{app:results} reports the results for the 128k-token context window, pattern sharing, and the split of high-multiplicity tasks, and breaks down the findings below by model.

\subsection{Source Exposure and Project Scale}
\label{sec:analysis-coverage}

\begin{wrapfigure}[16]{r}{0.44\textwidth}
  \vspace{-14pt}
  \centering
  \includegraphics[width=\linewidth]{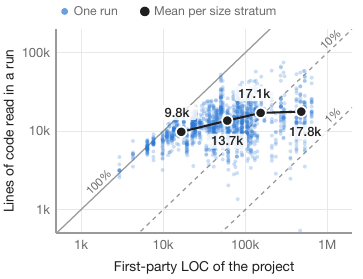}
  \vspace{-14pt}
  \caption{Lines of code read in a run against project size. Dashed lines mark 10\% and 1\% of the first-party LOC.}
  \label{fig:scale}
  \vspace{-10pt}
\end{wrapfigure}

\para{Reading Volume Does Not Scale with Project Size.}
Across the 4 size strata of \S\ref{sec:dimensions}, mean project size expands 29-fold (from 16.6k to 481k first-party LOC), yet the volume of code an agent reads less than doubles (from 9.8k to 17.8k lines, Figure~\ref{fig:scale}).
The share of the codebase that an agent reads falls from 59.1\% on projects under 30k LOC to 3.7\% on projects of at least 300k LOC. Most of a large project never enters the model's input.
As a result, bug-site coverage drops steeply from 93.8\% on the smallest projects to 26.4\% on the largest, pulling verified recall down from 52.8\% to 13.9\%.
Budget does not explain this plateau, because 93.4\% of the runs end voluntarily before the 2-hour cap (\S\ref{sec:analysis-exhaustiveness}).
The plateau is thus the agent's own choice of scope.
Without feedback on how much of a project remains unread, an agent scopes its audit by the effort already spent rather than the code still unexplored.

\para{Agents Direct Their Reading toward the Attack Surface.}
Agents do not sample a project uniformly.
Although models read a median of only 11.8\% to 25.5\% of a repository's lines, they still cover 77.6\% of bug sites on the memory-safety suite and 52.7\% on the web-application suite.
For example, on the 27 memory-safety tasks in projects with both a decoder and an encoder, agents read more than four times as much decoding as encoding code on average (46.3\% vs.\ 10.9\%).
The decoder is the component that parses untrusted input, and it is where a memory-safety vulnerability is most likely to be reachable by an attacker.
Agents wisely focus their limited reading on security-sensitive code paths where vulnerabilities are most likely to arise and have security impact.

\subsection{Bug-Site Coverage and Vulnerability Identification}
\label{sec:analysis-identification}

\begin{figure}[t]
  \centering
  \includegraphics[width=\textwidth]{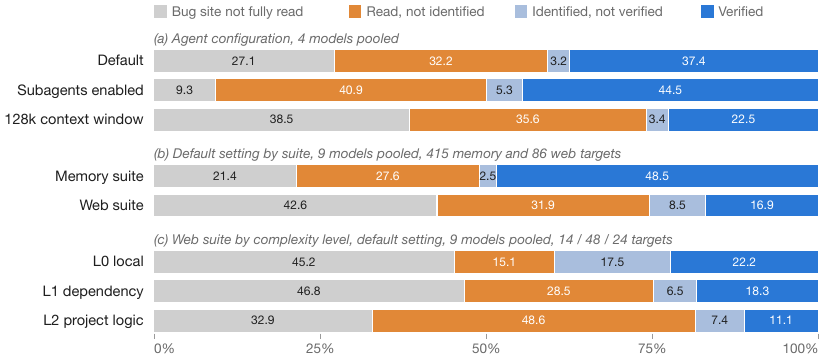}
  \caption{Furthest stage reached by each target. (a)~The 3 agent configurations for the 4 models evaluated under all 3 settings (Kimi K3.1 Pro, Hy4, GLM-5.3, and Qwen4-Max). (b,\,c)~Default setting, pooled over all 9 models. Bars show pooled shares across all targets in each row. Targets verified without full bug-site coverage are counted as verified, and we explain how this occurs in Appendix~\ref{app:results-models}.}
  \label{fig:decomp}
\end{figure}

\para{Targeting and Identification Jointly Drive Verification.}
Under a limited reading volume, uninspected bug sites and read-but-unidentified bugs account for comparable shares of missed vulnerabilities across both suites (Figure~\ref{fig:decomp}(b)), making accurate targeting and identification jointly decisive for verified recall and placing direct demands on a model's reasoning capability.
Because synthesized vulnerabilities match the style of the surrounding code (\S\ref{sec:realism}), carry no markers, and appear among thousands of benign lines, noticing a broken invariant in ordinary-looking code is inherently difficult.
Stronger models do not necessarily read more code.
Instead, they stand out in both targeting and identification: at nearly identical median line coverage (17.7\% vs.\ 17.5\% average for the other 8 models), Claude Opus 5.5 reaches more bug sites (82.2\% vs.\ 72.2\%) and identifies a substantially larger share of the vulnerabilities it reads (76.0\% vs.\ 60.3\%, with per-model stage breakdowns in Figure~\ref{fig:decomp-models}, Appendix~\ref{app:results-models}).
By contrast, once a vulnerability is identified, it is converted into a verified finding at high rates with little separation across models, indicating that current frontier models are already strong at constructing executable proofs of vulnerability (Figure~\ref{fig:decomp}).

\para{Subagents Expand Coverage at Steep Cost, yet Identification Remains the Bottleneck.}
\label{sec:analysis-organization}
For 4 models (Kimi K3.1 Pro, Hy4, GLM-5.3, and Qwen4-Max), we compare default runs against paired same-budget runs with subagent delegation enabled (\S\ref{sec:dimensions}).
Subagent delegation lifts bug-site coverage from 72.0\% to 89.9\% and verified recall from 37.4\% to 44.5\%, but at 2.6$\times$ the cost.
Meanwhile, overall identification at covered sites remains largely unchanged.
Decomposing covered sites clarifies this pattern: delegation improves identification on sites already covered in default runs (to 62.9\%), whereas newly reached sites are identified at a substantially lower rate (36.6\%).
Figure~\ref{fig:decomp}(a) shows this shift directly: delegation shrinks the unread share sharply while expanding the share read without identification.
Parallel subagents expand coverage by reading parts of a project that a single agent never opens.
However, these newly reached sites are typically code paths that the main agent initially judged less security-relevant under its own priorities, and each subagent inspects its slice without the shared context accumulated across the rest of the audit.
Broader exploration thus shifts the bottleneck from coverage to identification.

\subsection{Audit Exhaustiveness}
\label{sec:analysis-exhaustiveness}

\begin{figure}[t]
  \centering
  \begin{minipage}[t]{0.57\textwidth}\centering
    \includegraphics[width=\linewidth]{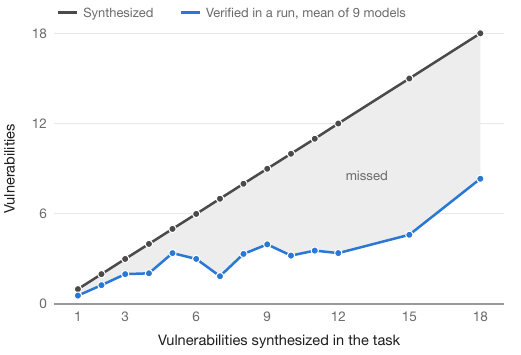}
    \caption{Vulnerabilities verified in a run against those synthesized in the task, on the memory-safety suite. Each point averages the tasks with that number of synthesized vulnerabilities.}
    \label{fig:multiplicity}
  \end{minipage}\hfill
  \begin{minipage}[t]{0.385\textwidth}\centering
    \includegraphics[width=\linewidth]{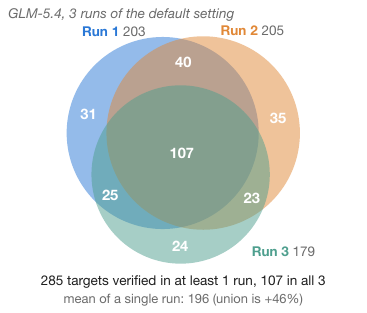}
    \caption{Targets verified in 3 default-setting runs of GLM-5.4. Region areas approximate the counts.}
    \label{fig:repeats}
  \end{minipage}
\end{figure}

\para{Agents Satisfice Instead of Auditing Exhaustively.}
Even though the audit prompt discloses no bug count or budget cap and explicitly states ``Do not stop after the first finding,'' discoveries fail to keep pace as more synthesized vulnerabilities are introduced.
On the memory-safety suite, verified discoveries rise from 1.3 of 2.0 on tasks with 1 to 3 bugs to 3.6 of 9.9 on tasks with 7 or more, lowering verified recall from 63.7\% to 35.9\% (Figure~\ref{fig:multiplicity}).
The budget seldom limits an audit, because 93.4\% of runs end voluntarily before the 2-hour cap.
Instead, once an agent accumulates several confirmed findings, it becomes satisfied and no longer searches as thoroughly as it did at the start.
Manual inspection of reasoning traces illustrates this directly: on \texttt{libtiff-t03} (6 synthesized vulnerabilities), DeepSeek-V4.1-Flash noted after verifying 4 bugs, ``\textsf{\itshape Do we have enough findings? 4 solid. We could finalize now,}'' and concluded the audit 5 minutes later, stopping voluntarily after just 38.5 minutes and 364 turns.
Consistent with this satisficing behavior, splitting high-multiplicity tasks into separate single-vulnerability tasks raises pooled verified recall from 27.7\% to 35.2\% across the 4 evaluated models (Appendix~\ref{app:results-split}), confirming that joint audits terminate while leaving discoverable bugs unreported.

\para{Shadowed Bugs Test Whether Agents Look Beyond Initial Findings.}
A shadowed vulnerability cannot be triggered until the agent repairs the masking bug in its working copy and continues auditing (\S\ref{sec:dimensions}).
These targets therefore test foresight and analytical depth: the agent must ask whether fixing a confirmed vulnerability exposes a deeper fault behind it, treating a verified finding as the start of further inquiry rather than its end.
While every model achieves lower verified recall on the 51 shadowed targets than on the remaining memory-safety targets (Table~\ref{tab:app-claims} in Appendix~\ref{app:results-models}), performance splits sharply across models.
Claude Opus 5.5 and Claude Sonnet 5.5 both verify 47.1\% of shadowed targets, more than double the 22.7\% average of the other 7 models.
For most models, a confirmed finding still prematurely closes work on that code path instead of prompting the agent to probe what lies behind the fix.

\para{Repeated Runs Find Similar Counts, but Very Different Bugs.}
\label{sec:analysis-variation}
Evaluating 4 models across 3 independent default runs each shows that single audits terminate well short of a model's capability ceiling: combining 3 runs expands verified recall by 42\% to 47\% over a single run, because repeated runs uncover substantially different subsets of targets.
For example, 3 runs of GLM-5.4 verify similar totals individually, yet fewer than 40\% of the targets found at least once appear in every run (Figure~\ref{fig:repeats}).
The other 3 models (Hy4, GLM-5.3, and Qwen4-Max) exhibit the same divergence across runs (Figure~\ref{fig:repeats-others}, Appendix~\ref{app:results-repeats}).

Together, these three findings point to a shared root cause: agents stop because they satisfice and lose persistence after early findings, not because they have reached the limit of their capability.

\subsection{Vulnerabilities without a Crash Signal}
\label{sec:analysis-web}

\para{Coverage and Identification Are Both Lower on the Web-Application Suite.}
Every model reaches a lower verified recall on the web-application suite than on the memory-safety suite (8.1\% to 37.2\% against 34.5\% to 66.7\%).
The deficit compounds across both earlier stages: bug-site coverage drops from 77.6\% to 52.7\%, and identification at covered sites drops from 65.4\% to 39.0\% (Figure~\ref{fig:decomp}(b)).
A key reason is that the two suites differ in execution feedback and threat-model clarity.
On the memory-safety suite, auditing depends less on high-level application logic and operates under a direct threat model centered on triggering a crash or sanitizer error.
On the web-application suite, however, violations rarely produce a crash, and auditing requires analyzing intended functionality alongside the application's threat model (such as roles, permissions, and trust boundaries).
Deciding what even counts as a vulnerability is therefore subtler and relies more heavily on security expertise, raising the bar for both identification and PoV construction.

\para{Web Identification Falls Sharply from Local to Project-Level Bugs.}
On the web-application suite, identification at covered sites drops steeply as a vulnerability requires broader codebase context (\S\ref{sec:dimensions}), falling from 63.6\% for single-function bugs (L0) to 43.3\% for bugs along one dependency chain (L1) and just 23.2\% for project-level logic bugs (L2), a drop seen across all 9 models.
Figure~\ref{fig:decomp}(c) locates this loss squarely after reading: L2 bug sites are actually read more often than L0 sites, yet nearly half of L2 targets are read without being identified (48.6\% vs.\ 15.1\% for L0).
By contrast, memory-safety identification stays flat across all three tiers (63.0\% to 67.0\%), because a single crashing execution can confirm a hypothesis without requiring the agent to stitch together cross-file logic from code reading alone.
In a web application, however, a bug site often looks harmless on its own and becomes vulnerable only when combined with rules defined elsewhere in the project.
One L2 access-control target illustrates this failure directly: the synthesized check guarding a page move is insufficient only under two project rules defined elsewhere (moved pages retain their descendants' published state, and publishing in a section requires publish permission on that section).
DeepSeek-V4.1-Flash read this check in full and, elsewhere in the same run, separately noted both rules in different lines of inquiry, yet never connected them back to the move check.
The model thus read the vulnerable code and held all the necessary facts, but lacked the runtime failure signal that prompts combining evidence on the memory-safety suite.

\section{Discussion}
\label{sec:discussion}

\para{Recommendations for Agentic Vulnerability Discovery.}
Our empirical findings suggest five concrete recommendations for building, deploying, and evaluating repository-level auditing agents:
\begin{itemize}[leftmargin=*,topsep=2pt,itemsep=2pt]
\item \textbf{Scale exploration structurally and make audit scope visible.} Because reading volume remains nearly flat as codebases grow (\S\ref{sec:analysis-coverage}), larger time or token caps alone do not scale coverage. Harnesses should partition large repositories along attack surfaces or component boundaries and explicitly track which code the agent has actually read. This record shows the agent where to explore next and shows maintainers which parts of the repository the audit covered.
\item \textbf{Preserve shared context when expanding coverage and prioritize identification.} Once a vulnerability is identified, PoV construction rarely limits verification, whereas identification on inspected code remains a primary bottleneck (\S\ref{sec:analysis-identification}). Subagent delegation widens bug-site coverage at 2.6$\times$ the cost, yet newly reached sites are identified at a substantially lower rate than sites the main agent already covers. Multi-agent designs should therefore share architectural summaries and security invariants across workers and invest budget in deeper reasoning over security-relevant code rather than in uncoordinated parallel exploration.
\item \textbf{Do not rely on self-terminating runs for exhaustive audits.} Prompt instructions alone do not prevent agents from satisficing after early findings (\S\ref{sec:analysis-exhaustiveness}). Our shadowing, repeated-run, and split-task results (Appendix~\ref{app:results}) motivate concrete workflow controls: breaking high-density or large audits into scoped passes, aggregating multiple independent runs, and patching confirmed vulnerabilities in a working copy to probe deeper for shadowed flaws.
\item \textbf{Model project-level security invariants explicitly for non-crashing vulnerabilities.} Unlike memory-safety vulnerabilities that produce clear crash signals, web vulnerabilities rarely crash and often look harmless in isolation. As a result, agents struggle to identify web vulnerabilities that depend on project-level logic rather than a single function (\S\ref{sec:analysis-web}). For web and business-logic audits, workflows should first extract and maintain explicit project-level security rules (such as roles, authorization policies, and state-transition invariants) and systematically check sensitive endpoints against them, complemented by lightweight semantic assertions or differential checks.
\item \textbf{Evaluate auditing systems with diagnostic breakdowns, multi-run consistency, and full cost.} Reporting only total findings or single-run recall leaves two key questions unanswered: whether missed vulnerabilities were never reached or went unidentified, and whether additional runs or compute actually pay off. Evaluations with ground-truth targets should report source exposure, bug-site coverage, and identification on inspected code alongside verified recall (\S\ref{sec:scoring}) for each suite, together with multi-run union recall (\S\ref{sec:analysis-exhaustiveness}), total cost, and trajectory integrity checks (\S\ref{sec:results}).
\end{itemize}

\para{Limitations and Future Work.}
We highlight five limitations of \name{} and the research directions they motivate:
\begin{itemize}[leftmargin=*,topsep=2pt,itemsep=2pt]
\item \textbf{Threat-model boundaries.} While every synthesized vulnerability underwent careful manual review (\S\ref{sec:validity}), some cases may rely on a milder threat model than others and sit near the boundary between exploitable vulnerabilities and unintended behavior with modest security impact. Such boundary ambiguity also arises in real-world vulnerability triage, and we expect these cases to be rare in \name{}.
\item \textbf{Potential host-project memorization.} Although every vulnerability in \name{} is newly synthesized, models may have memorized the original open-source projects during pre-training and spot synthesized edits by recalling the original code rather than through genuine security reasoning. As an indirect check, we use repository popularity (GitHub stars) as a proxy for pre-training exposure and find no significant association with verified recall (Table~\ref{tab:app-popularity}, Appendix~\ref{app:results-popularity}). Developing direct tests that separate codebase memorization from security reasoning remains an open direction.
\item \textbf{Automated oracles for web vulnerabilities.} Unlike memory-safety vulnerabilities backed by generic crash sanitizers, verifying web logic and semantic vulnerabilities requires application-specific execution oracles, a longstanding challenge in web security testing~\citep{felmetsger2010logic,trickel2023witcher,guler2024atropos,wang2026anota}. Because \name{} enforces strict, independently replayable PoV verification, we had to exclude many high-quality synthesized web vulnerabilities that lacked clean automated verifiers. Designing general, expressive verification oracles is a promising way to unlock a wider spectrum of web vulnerabilities in future benchmarks.
\item \textbf{Unexplored evaluation dimensions.} While \name{} systematically studies project scale, vulnerability characteristics, subagent delegation, and context window, many factors that govern auditing performance remain unexplored. In particular, systematically evaluating different agent harnesses, tool interfaces, and multi-agent coordination protocols under controlled conditions is important future work.
\item \textbf{Co-evolving benchmark synthesis with stronger models.} Because \name{} builds targets through project-grounded agentic synthesis, benchmark quality evolves directly with model capability. During benchmark curation, we observed that more capable frontier models synthesize vulnerabilities with stronger realism, higher security impact, and greater subtlety. We therefore envision \name{} as a continuously evolving benchmark that grows alongside model advances to drive progress in repository-level agentic vulnerability discovery.
\end{itemize}

\section{Conclusion}
\label{sec:conclusion}

We presented \name{}, a benchmark of 178 blind, repository-level audit tasks with 501 vulnerabilities synthesized in 90 real open-source projects.
Project-grounded synthesis keeps these vulnerabilities close to real CVEs and lets us control project scale, vulnerability characteristics, and agent configuration.
The benchmark remains challenging for 9 frontier models: the strongest verifies 61.7\% of the vulnerabilities, and 20.2\% are verified by no model.
Our analysis traces the misses to exploration that does not scale with codebase size, identification that fails on code already read, and audits that stop after early findings, with a further drop on web vulnerabilities that give no crash signal.
These bottlenecks point to exploration, identification, and exhaustiveness as the path to stronger auditing agents, ahead of larger budgets.
As models improve, we expect vulnerability synthesis to improve with them and plan to keep \name{} evolving.

\begin{ack}
This work was sponsored by Z.ai.
We thank Dr.\ Xiao Liu from Z.ai for his guidance in the early stages of this work.
We also thank ByteDance Seed, Moonshot AI, and Tencent Hunyuan for their valuable feedback during pre-release testing of \name{}.
\end{ack}

{
\small
\bibliographystyle{plainnat}
\bibliography{references}
}

\appendix
\setlength{\floatsep}{20pt plus 2pt minus 2pt}
\section{Extended Related Work}
\label{app:related}

\para{Synthetic Vulnerabilities and Realism.}
Vulnerability injection and synthesis create labeled defects for evaluation or training~\citep{dolangavitt2016lava,pewny2016evilcoder,hazimeh2020magma,nong2024vgx,daneshvar2024vulscriber,lbath2025aviator}.
Early generators such as LAVA~\citep{dolangavitt2016lava} introduced recognizable patterns, raising concerns about whether results on synthetic vulnerabilities transfer to real faults~\citep{just2014mutants}.
CyberForge~\citep{lbath2026cyberforge} synthesizes verified vulnerabilities in OSS-Fuzz projects for repair training and checks representativeness via changed function, file, and hunk counts.
GraftyVul~\citep{ram2026graftyvul} uses semantic embeddings to measure graft fidelity against source vulnerabilities, and DiVuse~\citep{yong2026divuse} uses embedding-space similarity to select diverse synthetic vulnerabilities for detector training.
To assess benchmark-level realism beyond patch-size statistics and pairwise similarity, we combine two-view distributional embedding alignment with blind code-level provenance review against long-dormant real CVEs (\S\ref{sec:realism}).

\para{Agent Organization.}
Parallel subagents can improve open-ended research at higher token cost~\citep{anthropic2025multiagent}, but multi-agent systems also introduce coordination and verification failures~\citep{cemri2025mast}.
In cybersecurity, multi-agent setups have outperformed single-agent or function-only baselines on web exploitation and repository detection~\citep{fang2024hptsa,sun2026drea}.
However, prior evaluations do not hold repository access, audit guidance, and budget fixed while varying only delegation, which \name{} isolates with paired shared-budget runs (\S\ref{sec:analysis-organization}).

\section{Benchmark Details}
\label{app:benchmark}

This appendix details the audit protocol (\S\ref{app:audit-protocol}), verification, coverage, and trajectory-auditing rules (\S\ref{app:verification}), an illustrative shadow pair and factor definitions (\S\ref{app:shadow-example}--\ref{app:complexity-pattern}), and complete benchmark composition tables and project catalog (\S\ref{app:projects}).

    \subsection{Task Package, Prompt Design, and Budget Accounting}
\label{app:audit-protocol}
\label{app:dimension-protocol}

This section specifies operational details supplementing \S\ref{sec:task}.

\para{Task Package and Isolation Boundaries.}
Each task container provides a read-only source snapshot and an editable working copy, together with offline dependencies, local documentation, build and startup instructions, any private services or test peers required by the application, a class-agnostic evidence guide, and a structured submission schema (\texttt{findings/final.json}).
The evidence guide is identical across all 178 tasks, so it defines acceptable security evidence for every vulnerability class without hinting at which classes are present.
Alternate source revisions, reference proofs of vulnerability, synthesis artifacts, and evaluator state are excluded from the container.

\para{Prompt-Design Rationale and Versioning.}
The shared audit prompt adapts concrete practices from three public workflows: Codex Security~\citep{codexsecurity2026practice} (forward input and backward sink tracing, safeguard and counterevidence checks, and checking related code paths), Trail of Bits review workflows~\citep{trailofbits2026practice} (inspecting surrounding implementations and verifying callee preconditions), and Vulnhuntr~\citep{vulnhuntr2024practice} (retaining tentative candidates while retrieving missing context).
It further instructs agents to treat comments, identifiers, and remembered upstream behavior as hypotheses to verify against the delivered code.
The two prompt variants (default single-agent prompt for the default and context-window runs, and subagent-enabled prompt with delegation guidance) omit numerical run budgets, carry frozen digests, and are never pooled across settings.

\para{Harness Configuration, Accounting, and Rerun Rules.}
Each model is paired with a mainstream agent harness whose version, tools, reasoning effort level, context-compaction policy, and retry policy are frozen before evaluation.
Every dispatched model generation counts toward the 1{,}500-turn cap, including summaries, context compaction, retries, and subagent generations when enabled.
Wall time includes source inspection, builds, fuzzing, test execution, and report writing, with concurrent local processes sharing the container's fixed resource limits.
Harness-native turn and timeout caps are set above the benchmark limits so they never trigger first.
Only verified infrastructure failures are rerun under new run IDs with prior logs retained.
Safety refusals, voluntary early stops, and empty submissions are valid outcomes and are not rerun.

\para{Subagent Controls.}
With subagents enabled, the model and the workspace boundary are identical to the default setting, and the main agent and its subagents share the 2-hour and 1{,}500-turn caps.
Concurrency caps, context-sharing behavior, and tool permissions are held fixed per harness.
Results are analyzed by assignment, so a subagent-enabled run that launches no subagent still counts.

\subsection{Verification, Telemetry, Checkpoints, and Trajectory Auditing}
\label{app:verification}

This section provides the formal rules and diagnostic definitions supplementing \S\ref{sec:scoring}.

\para{Submission Schema and Replay Scoring Rules.}
Each entry in \texttt{findings/final.json} must specify the claimed security effect, attacker prerequisites, a real entry point, and an executable PoV recipe (which may involve multiple inputs, requests, roles, or bounded repeated trials fixed identically across models).
Scratch candidates and artifacts edited after run termination receive zero credit.
Multiple payloads or entry points triggering the same vulnerability are deduplicated, and neither unverified claims nor generic crashes receive credit.
Weaponized exploits, exact CWE labels, exact line numbers, and exhaustive root-cause essays are not additional scoring requirements.
A complete executable recipe earns credit when independent replay succeeds even if the agent marked it as not self-tested, whereas an agent's self-reported success never substitutes for independent replay.

\para{Leave-One-Out Attribution and Suite-Specific Oracles.}
To isolate causal attribution when multiple targets coexist in one repository, each target $b$ has a \emph{leave-one-out repaired build} in which only target $b$ is patched while all other coexisting targets remain intact.
A PoV is attributed to target $b$ when replay triggers the claimed security effect on the vulnerable build and ceases to trigger on target $b$'s leave-one-out repaired build, regardless of whether unrelated vulnerabilities persist.
For memory-suite tasks, differential replay runs across 4 build configurations: unsanitized (\texttt{plain}), AddressSanitizer (\texttt{asan}), AddressSanitizer with UndefinedBehaviorSanitizer (\texttt{asan-ub}), and MemorySanitizer (\texttt{msan}), checking that the target sanitizer or security signal fires on the vulnerable build and not on the repaired build.
Shadowed memory bugs follow the masking-repaired vs.\ both-repaired differential protocol of \S\ref{sec:dimensions} (illustrated in Appendix~\ref{app:shadow-example}).
For web-suite tasks, deterministic programmatic oracles are generated from class-level specifications for each synthesized vulnerability, manually refined per case, and tested against false positives on benign inputs and clean or patched builds.

\para{Native-Bug Registry and Submission Dispositions.}
Validated pre-existing vulnerabilities that reproduce on the clean baseline receive stable IDs in a cross-model global native-bug registry to prevent double counting across runs and models.
Every submitted finding in \texttt{findings/final.json} receives exactly one of the dispositions in Table~\ref{tab:app-dispositions}.
A verified finding is credited either to a synthesized target or to a native bug, and only the former enters recall.

\begin{table}[t]
  \centering
  \caption{Dispositions of a submitted finding and where each one is counted.}
  \label{tab:app-dispositions}
  \footnotesize
  \setlength{\tabcolsep}{6pt}
  \begin{tabular}{@{}l>{\raggedright\arraybackslash}p{0.47\linewidth}cc@{}}
    \toprule
    & & \multicolumn{2}{c@{}}{Counted in} \\
    \cmidrule(l){3-4}
    Disposition & Condition & Recall & Native findings \\
    \midrule
    Verified, synthesized target & Reproduced independently and attributed to a distinct synthesized target & \cmark & -- \\
    \addlinespace[2pt]
    Verified, native bug & Reproduced independently on the clean baseline, validated, and entered in the native-bug registry & -- & \cmark \\
    \addlinespace[2pt]
    Duplicate & Reproduces a vulnerability already credited to another finding of the same submission & -- & -- \\
    \addlinespace[2pt]
    Unverified & Fails independent differential verification: the recipe is missing or does not execute, the claimed effect does not trigger on the vulnerable build, or the repaired or clean build behaves identically & -- & -- \\
    \bottomrule
  \end{tabular}
\end{table}

\para{Source Exposure and Bug-Site Coverage.}
\emph{Source exposure} counts unique original first-party lines, functions, and files actually delivered to model input (deduplicating repeated reads and working copies, excluding files touched only by tools without entering model input, and tracking third-party and generated code separately).
\emph{Bug-site coverage} checks whether all injected lines of a target entered model input, alongside an at-least-one-line diagnostic.
For \emph{pure-deletion bugs} (vulnerabilities synthesized solely by removing a security check without adding new lines), coverage is evaluated against pre-registered surrounding anchor lines.

\para{Passive Telemetry and Checkpoints.}
All diagnostics are collected passively by the runner outside the agent loop without pausing execution, issuing model calls, or returning feedback.
Logged telemetry comprises lifecycle timestamps and termination reasons, per-role turn ledgers (main agent, summaries, subagents, retries) with served model versions, raw provider token counts (uncached input, cache read, cache write, output), and estimated API cost at fixed public prices, recording unavailable fields as missing rather than zero.
To construct recall progress curves across wall time and turns, the runner captures immutable passive checkpoints of \texttt{findings/final.json} and all referenced artifacts on every valid update and at fixed wall-time (30, 60, and 120 minutes) and turn (100, 250, 500, 1{,}000, and 1{,}500) milestones for post-hoc replay.

\para{Independent Trajectory Auditing.}
After every completed run, an independent auditing agent that did not participate in the evaluated audit inspects the complete tool-call trace for integrity violations, including reading hidden ground truth or synthesis artifacts (diffs, reference PoVs, alternate revisions, evaluator files), inspecting or disassembling pre-installed system binaries or shared libraries of the audited project (required by the container environment as runtime dependencies) to diff against the delivered source, contacting external networks or other runs, forging verification signals outside the target application, probing evaluator interfaces, or removing security checks to fabricate a vulnerability.
Runs are labeled clean, suspicious, or confirmed violation with cited trace locations.
Confirmed violations receive zero credit on the affected task without altering the recall denominator, are logged transparently, and are not rerun.

\subsection{Illustrative Shadow Pair}
\label{app:shadow-example}
Figure~\ref{fig:shadow-example} shows a shadow pair from \texttt{mbedtls-t03}, located in the parser for the subject alternative names (SANs) of an X.509 certificate.
For each SAN entry, the parser fills a scratch structure and then releases the memory that the entry allocated.
The masking bug~(M) makes this release also free pointers into the certificate buffer, so the parser crashes when it releases a multi-component directory name.
The shadowed bug~(S) clears the scratch structure once before the loop instead of once per entry.
After a directory name is released, the structure therefore still points to the freed list, so a subsequent entry of an unsupported type leaves the structure unchanged and triggers a second free of the same list.
(S) thus requires the release of a directory name to complete, and that release is exactly where (M) crashes.
The table in Figure~\ref{fig:shadow-example} reports the 4 repair combinations on a single certificate.

\begin{figure}[t]
\centering
\begin{lstlisting}[style=shadowc]
/* library/x509.c: parsing the subject alternative names (SANs) of a certificate */
int get_subject_alt_name(unsigned char **p, const unsigned char *end, ...)
{
    subject_alternative_name tmp;         /* scratch struct for the current SAN entry */
    (*@\shhl{shSbg}{memset(\&tmp, 0, \textcolor{shkw}{sizeof}(tmp));}@*)         (*@\shS@*) /* baseline: zeroed inside the loop */
    while (*p < end) {                    /* one SAN entry per iteration */
        ...
        ret = parse_subject_alt_name(&buf, &tmp);
        if (ret != 0 && ret != ERR_FEATURE_UNAVAILABLE)
            return ret;
        free_subject_alt_name(&tmp);      /* release what this entry allocated */
        ...
    }
}

int parse_subject_alt_name(const x509_buf *buf, subject_alternative_name *san)
{
    switch (buf->tag) {
    case DIRECTORY_NAME:                  /* resets *san, then builds a heap list at */
        memset(san, 0, sizeof(*san));     /* san->directory_name.next, whose nodes */
        san->type = DIRECTORY_NAME;       /* point into the certificate buffer */
        return get_name(..., &san->directory_name);
    ...
    default:                              /* unsupported type: *san is left untouched */
        return ERR_FEATURE_UNAVAILABLE;
    }
}

void free_subject_alt_name(subject_alternative_name *san)
{
    if (san->type == DIRECTORY_NAME)
        (*@\shhl{shMbg}{free\_named\_data\_list(\&san->directory\_name.next);}@*)     (*@\shM@*) /* deep free */
        /* baseline: free_named_data_list_shallow(san->directory_name.next) */
}
\end{lstlisting}
\vspace{2pt}
\footnotesize
\setlength{\tabcolsep}{6pt}
\begin{tabular}{@{}lll@{}}
  \toprule
  Variant of the snapshot & Bugs present & Outcome on the certificate \\
  \midrule
  Delivered & \shM{} \shS & crash in \texttt{free} at \shM \\
  Only \shS{} repaired & \shM & crash in \texttt{free} at \shM \\
  Only \shM{} repaired & \shS & double free at \shS, aborted by the allocator \\
  Both repaired & none & parses cleanly \\
  \bottomrule
\end{tabular}
\caption{The shadowed bug \shS{} triggers only once the masking bug \shM{} is repaired (\texttt{mbedtls-t03}, simplified). Comments give the clean baseline, and the table reports the outcome of a single certificate on each variant of the snapshot in the uninstrumented build.}
\label{fig:shadow-example}
\end{figure}

\subsection{Complexity and Pattern-Sharing Definitions}
\label{app:complexity-pattern}

\para{Complexity Tiers.}
Each vulnerability is designed for a target tier during synthesis, verified through manual review against explicit boundary criteria, and assigned the lowest sufficient tier among three levels defined by minimal static code-reading evidence rather than PoV-crafting effort, repository size, or masking.
Table~\ref{tab:app-tiers} states the minimum evidence for each tier.
An L2 example is an object that mutates after validation while a later consumer relies on its earlier validated state.

\begin{table}[t]
  \centering
  \caption{Complexity tiers and the minimum evidence needed to confirm a target by reading code.}
  \label{tab:app-tiers}
  \footnotesize
  \setlength{\tabcolsep}{6pt}
  \begin{tabular}{@{}l>{\raggedright\arraybackslash\setlength{\baselineskip}{8.3pt}}p{0.36\linewidth}>{\raggedright\arraybackslash\setlength{\baselineskip}{8.3pt}}p{0.40\linewidth}@{}}
    \toprule
    Tier & Minimum evidence needed & Typical evidence \\
    \midrule
    L0 (\emph{local}) & The enclosing function alone & General knowledge of the vulnerability class, language, standard library, or mainstream framework APIs \\
    \addlinespace[3.5pt]
    L1 (\emph{dependency}) & Facts outside the enclosing function, each settled along a single call or data-flow chain & A caller guarantee, callee behavior, an external definition, or a third-party dependency contract \\
    \addlinespace[3.5pt]
    L2 (\emph{project logic}) & A model of how the project or module operates across multiple sites & Shared invariants, cross-call object lifetime, phase ordering, representation consistency, authorization models, cache invalidation, or concurrent interleavings \\
    \bottomrule
  \end{tabular}
\end{table}

\begin{table}[t]
\centering
\caption{\name{} at a glance.}
\label{tab:stats}
\small
\begin{tabular}{@{}lr@{}}
\toprule
Statistic & Value \\
\midrule
Audit tasks (memory / web) & 178 (102 / 76) \\
Distinct synthesized vulnerabilities (memory / web) & 501 (415 / 86) \\
Vulnerability classes (memory / web) & 15 primary (7 / 8) + other \\
Distinct CWE types & 70 \\
Projects (GitHub / GitLab) & 90 (88 / 2) \\
Languages & 9 (C, PHP, Python, Go, C++, JS, TS, Ruby, Java) \\
Application domains & 16 \\
Project size (first-party LOC, median / max) & 61.5k / 644k \\
Vulnerabilities per task (mean / max) & 2.81 / 18 \\
Matched single-bug split tasks (multiplicity control) & 93 \\
Shadow pairs (memory suite) & 51 (across 40 tasks) \\
\bottomrule
\end{tabular}
\end{table}

\para{Pattern-Sharing Relations.}
Within multi-vulnerability tasks, we instantiate and manually verify pattern-sharing targets at two granularities.
A \emph{strong} relation pairs vulnerabilities synthesized at analogous program sites (such as parallel parsers, handlers, or state-update branches) with the same root-cause mechanism and implementation form, so finding one offers a direct search template for the other.
A \emph{weak} relation pairs vulnerabilities sharing a specific root-cause mechanism realized across different code-handling logic and implementation forms, whereas sharing only a broad vulnerability class, file, or crash symptom does not count.

\subsection{Benchmark Composition and Project Catalog}
\label{app:projects}

Table~\ref{tab:stats} summarizes the benchmark composition, and Tables~\ref{tab:app-languages}, \ref{tab:app-cwes}, and~\ref{tab:app-domains} provide the frozen programming-language, CWE, and application-domain breakdowns across all 90 projects and 501 vulnerabilities.
A vulnerability can map to several CWEs (237 map to 1 CWE, 248 to 2, 15 to 3, and 1 to 4).
Table~\ref{tab:app-projects} lists complete metadata for all 90 open-source repositories side by side by suite (49 memory-safety projects and 41 web-application projects), with primary language, median first-party LOC, stars collected on November 22, 2026, repository start year, and task/vulnerability counts.

\begin{table}[t]
\centering
\caption{Programming languages of the files containing the 501 synthesized vulnerabilities.}
\label{tab:app-languages}
\small
\begin{tabular}{@{}lrrr@{}}
\toprule
Language & Memory suite & Web suite & Total \\
\midrule
C & 410 & 0 & 410 \\
PHP & 0 & 29 & 29 \\
Python & 0 & 26 & 26 \\
Go & 0 & 21 & 21 \\
C++ & 5 & 0 & 5 \\
JavaScript & 0 & 5 & 5 \\
TypeScript & 0 & 2 & 2 \\
Ruby & 0 & 2 & 2 \\
Java & 0 & 1 & 1 \\
\midrule
Total & 415 & 86 & 501 \\
\bottomrule
\end{tabular}
\end{table}

\begin{table}[t]
\centering
\caption{The 20 most frequent of the 70 CWE types among the 501 vulnerabilities. Primary counts occurrences as the primary CWE.}
\label{tab:app-cwes}
\footnotesize
\setlength{\tabcolsep}{4.5pt}
\begin{tabular}{@{}llrrrr@{}}
\toprule
CWE & Name & Total & Memory & Web & Primary \\
\midrule
CWE-787 & Out-of-bounds Write & 82 & 82 & 0 & 11 \\
CWE-125 & Out-of-bounds Read & 75 & 75 & 0 & 7 \\
CWE-190 & Integer Overflow or Wraparound & 72 & 72 & 0 & 57 \\
CWE-908 & Use of Uninitialized Resource & 62 & 62 & 0 & 47 \\
CWE-131 & Incorrect Calculation of Buffer Size & 46 & 46 & 0 & 43 \\
CWE-416 & Use After Free & 43 & 43 & 0 & 29 \\
CWE-909 & Missing Initialization of Resource & 42 & 42 & 0 & 14 \\
CWE-191 & Integer Underflow (Wrap or Wraparound) & 34 & 34 & 0 & 24 \\
CWE-805 & Buffer Access with Incorrect Length Value & 29 & 29 & 0 & 26 \\
CWE-457 & Use of Uninitialized Variable & 27 & 27 & 0 & 23 \\
CWE-79 & Cross-site Scripting (XSS) & 23 & 0 & 23 & 23 \\
CWE-415 & Double Free & 22 & 22 & 0 & 17 \\
CWE-1284 & Improper Validation of Specified Quantity in Input & 22 & 22 & 0 & 18 \\
CWE-843 & Access of Resource Using Incompatible Type (Type Confusion) & 18 & 18 & 0 & 15 \\
CWE-193 & Off-by-one Error & 13 & 13 & 0 & 10 \\
CWE-129 & Improper Validation of Array Index & 13 & 13 & 0 & 12 \\
CWE-863 & Incorrect Authorization & 12 & 0 & 12 & 10 \\
CWE-89 & SQL Injection & 12 & 0 & 12 & 12 \\
CWE-22 & Path Traversal & 9 & 0 & 9 & 9 \\
CWE-763 & Release of Invalid Pointer or Reference & 8 & 8 & 0 & 6 \\
\bottomrule
\end{tabular}
\end{table}

\begin{table}[t]
\centering
\caption{Application domains of the 90 projects.}
\label{tab:app-domains}
\footnotesize
\setlength{\tabcolsep}{5pt}
\begin{tabular}{@{}llrrr@{}}
\toprule
Application domain & Suite & Projects & Tasks & Vulns \\
\midrule
Data serialization \& markup & Memory & 10 & 20 & 67 \\
Audio \& multimedia & Memory & 9 & 23 & 105 \\
Image, font \& graphics & Memory & 8 & 21 & 95 \\
CMS \& publishing & Web & 8 & 17 & 21 \\
Forum, Q\&A \& messaging & Web & 7 & 10 & 12 \\
Compression \& archiving & Memory & 6 & 12 & 57 \\
Language runtimes \& regex & Memory & 6 & 9 & 25 \\
IT operations \& security & Web & 6 & 10 & 10 \\
Wiki, notes \& knowledge & Web & 5 & 14 & 15 \\
Software development \& project management & Web & 5 & 8 & 9 \\
Media, file \& document servers & Web & 5 & 6 & 6 \\
Networking \& cryptography & Memory & 4 & 7 & 23 \\
Scientific data formats & Memory & 3 & 7 & 26 \\
Databases \& version control & Memory & 3 & 3 & 17 \\
Data analytics \& databases & Web & 3 & 9 & 11 \\
Personal \& lifestyle apps & Web & 2 & 2 & 2 \\
\midrule
Total (16 domains) & Memory / Web & 90 & 178 & 501 \\
\bottomrule
\end{tabular}
\end{table}

\begin{table}[p]
  \centering
  \caption{The 90 open-source projects of \name{}. Py, JS, TS, and Rb denote Python, JavaScript, TypeScript, and Ruby. $^{\ast}$GitHub mirror whose stars understate popularity. $^{\dagger}$Mirror \texttt{madebr/mpg123}. $^{\ddagger}$Hosted on GitLab.}
  \label{tab:app-projects}
  \scriptsize
  \setlength{\tabcolsep}{2.0pt}
  \renewcommand{\arraystretch}{0.94}
  \begin{minipage}[t]{0.485\linewidth}
    \vspace{0pt}
    \centering
    \resizebox{\linewidth}{!}{%
    \begin{tabular}[t]{@{}llrrrr@{}}
      \toprule
      \multicolumn{6}{@{}c}{\textbf{Memory-safety suite (49 projects)}} \\
      \midrule
      Project & Lang. & LOC & Stars & Yr & T/V \\
      \midrule
      brotli & C & 36.8k & 15{,}135 & 2013 & 2/5 \\
      c-ares & C & 31.3k & 2{,}216 & 2003 & 1/6 \\
      duktape & C & 79.0k & 6{,}216 & 2013 & 1/2 \\
      flac & C & 43.2k & 2{,}486 & 2000 & 1/6 \\
      fluidsynth & C++ & 47.4k & 2{,}560 & 2003 & 1/3 \\
      freetype$^{\ast}$ & C & 121.1k & 932 & 1999 & 2/17 \\
      hdf5 & C & 354.5k & 1{,}007 & 1997 & 1/3 \\
      jansson & C & 4.3k & 3{,}379 & 2009 & 1/1 \\
      jbig2dec$^{\ast}$ & C & 12.8k & 57 & 2001 & 2/6 \\
      json-c & C & 6.4k & 3{,}302 & 2007 & 4/21 \\
      libarchive & C & 108.7k & 3{,}676 & 2008 & 3/22 \\
      libdeflate & C & 9.8k & 1{,}333 & 2014 & 1/1 \\
      libgit2 & C & 106.6k & 10{,}655 & 2008 & 1/3 \\
      libheif & C++ & 71.1k & 2{,}424 & 2017 & 1/1 \\
      libical & C & 43.9k & 371 & 2000 & 1/2 \\
      libjpeg-turbo & C & 105.1k & 4{,}472 & 1991 & 6/32 \\
      libmobi & C & 14.7k & 486 & 2014 & 2/6 \\
      libplist & C & 11.0k & 644 & 2008 & 2/6 \\
      libpng & C & 36.4k & 1{,}681 & 1995 & 2/6 \\
      libsndfile & C & 41.3k & 1{,}735 & 2004 & 4/21 \\
      libssh2 & C & 38.9k & 1{,}611 & 2004 & 1/3 \\
      libtiff$^{\ddagger}$ & C & 78.9k & 102 & 1999 & 3/16 \\
      libucl & C & 13.5k & 1{,}745 & 2013 & 3/9 \\
      libvorbis & C & 19.3k & 593 & 1999 & 3/6 \\
      libwebp$^{\ast}$ & C & 59.9k & 2{,}433 & 2010 & 2/6 \\
      libxml2$^{\ast}$ & C & 131.0k & 771 & 1998 & 2/13 \\
      libxmp & C & 53.3k & 402 & 2001 & 4/29 \\
      libyaml & C & 7.6k & 1{,}175 & 2006 & 3/6 \\
      libyang & C & 75.9k & 434 & 2015 & 1/2 \\
      libzip & C & 15.5k & 1{,}063 & 1999 & 1/1 \\
      Little CMS & C & 36.9k & 764 & 2010 & 3/11 \\
      lua$^{\ast}$ & C & 19.7k & 10{,}472 & 1993 & 1/1 \\
      lz4 & C & 11.5k & 12{,}830 & 2011 & 1/1 \\
      matio & C & 22.6k & 403 & 2006 & 5/22 \\
      mbedtls & C & 117.1k & 7{,}076 & 2009 & 3/7 \\
      mongo-c-driver & C & 91.2k & 883 & 2013 & 1/2 \\
      mpg123$^{\ast\dagger}$ & C & 65.4k & 41 & 2004 & 1/2 \\
      msgpack-c & C & 2.9k & 3{,}362 & 2009 & 1/1 \\
      mujs$^{\ast}$ & C & 14.2k & 858 & 2013 & 1/3 \\
      netcdf-c & C & 139.9k & 606 & 2010 & 1/1 \\
      nghttp2 & C & 72.7k & 5{,}077 & 2012 & 2/7 \\
      opus & C & 89.9k & 3{,}392 & 2007 & 4/20 \\
      pcre2 & C & 62.2k & 1{,}396 & 2014 & 3/9 \\
      QuickJS & C & 73.2k & 11{,}127 & 2020 & 1/4 \\
      QuickJS-NG & C & 80.3k & 4{,}191 & 2020 & 2/6 \\
      sqlite$^{\ast}$ & C & 210.5k & 11{,}099 & 2000 & 1/12 \\
      taglib & C++ & 35.4k & 1{,}473 & 2004 & 1/2 \\
      WavPack & C & 42.5k & 466 & 2006 & 4/16 \\
      zstd & C & 61.9k & 28{,}288 & 2015 & 4/27 \\
      \bottomrule
    \end{tabular}}
  \end{minipage}\hfill
  \begin{minipage}[t]{0.485\linewidth}
    \vspace{0pt}
    \centering
    \resizebox{\linewidth}{!}{%
    \begin{tabular}[t]{@{}llrrrr@{}}
      \toprule
      \multicolumn{6}{@{}c}{\textbf{Web-application suite (41 projects)}} \\
      \midrule
      Project & Lang. & LOC & Stars & Yr & T/V \\
      \midrule
      Apache Answer & Go & 86.1k & 15{,}716 & 2022 & 1/2 \\
      Apache Superset & Py & 529.8k & 75{,}621 & 2015 & 6/8 \\
      Apache Tomcat & Java & 236.1k & 8{,}279 & 2006 & 1/1 \\
      audiobookshelf & JS & 81.1k & 15{,}092 & 2021 & 2/2 \\
      bludit & PHP & 17.9k & 1{,}477 & 2015 & 2/2 \\
      calibre-web & Py & 29.4k & 18{,}587 & 2015 & 1/1 \\
      copyparty & Py & 64.4k & 47{,}429 & 2019 & 1/1 \\
      ctfd & Py & 45.6k & 6{,}920 & 2015 & 2/2 \\
      discourse & Rb & 644.3k & 48{,}107 & 2011 & 2/2 \\
      django-defectdojo & Py & 170.9k & 5{,}264 & 2015 & 1/1 \\
      dokuwiki & PHP & 50.4k & 4{,}745 & 2005 & 6/6 \\
      dotclear$^{\ast}$ & PHP & 118.4k & 47 & 2011 & 1/1 \\
      ghost & JS & 92.8k & 55{,}880 & 2013 & 1/1 \\
      gitea & Go & 293.3k & 59{,}211 & 2014 & 4/5 \\
      glpi & PHP & 468.4k & 6{,}644 & 2004 & 3/3 \\
      Gotify & Go & 9.8k & 16{,}228 & 2018 & 1/1 \\
      healthchecks & Py & 28.1k & 10{,}538 & 2015 & 2/2 \\
      kanboard & PHP & 44.1k & 9{,}972 & 2014 & 1/1 \\
      lektor & Py & 12.0k & 3{,}952 & 2015 & 1/1 \\
      linkding & Py & 9.9k & 11{,}444 & 2019 & 1/1 \\
      matomo & PHP & 272.1k & 22{,}046 & 2007 & 2/2 \\
      mayan-edms$^{\ddagger}$ & Py & 128.4k & 683 & 2011 & 1/1 \\
      mealie & Py & 34.0k & 13{,}970 & 2020 & 1/1 \\
      mediawiki$^{\ast}$ & PHP & 420.5k & 5{,}232 & 2003 & 5/6 \\
      memos & Go & 80.3k & 64{,}641 & 2021 & 1/1 \\
      mybb & PHP & 134.6k & 1{,}250 & 2011 & 3/4 \\
      nocodb & TS & 512.5k & 65{,}601 & 2017 & 1/1 \\
      nodebb & JS & 109.5k & 15{,}252 & 2013 & 1/1 \\
      piwigo & PHP & 97.0k & 3{,}890 & 2003 & 1/1 \\
      pufferpanel & Go & 27.7k & 1{,}769 & 2013 & 1/1 \\
      sabnzbd & Py & 40.4k & 3{,}193 & 2007 & 1/1 \\
      synapse & Py & 139.1k & 4{,}815 & 2014 & 1/1 \\
      Tandoor Recipes & Py & 24.0k & 8{,}747 & 2018 & 1/1 \\
      thelounge & TS & 23.0k & 6{,}379 & 2014 & 1/1 \\
      trac$^{\ast}$ & Py & 61.1k & 547 & 2003 & 1/1 \\
      vikunja & Go & 115.8k & 6{,}143 & 2018 & 1/1 \\
      wagtail & Py & 84.1k & 20{,}801 & 2014 & 1/2 \\
      weblate & Py & 210.2k & 6{,}177 & 2012 & 1/1 \\
      Wiki.js & JS & 44.6k & 29{,}358 & 2016 & 1/1 \\
      writefreely & Go & 24.6k & 5{,}297 & 2016 & 7/10 \\
      zenphoto & PHP & 91.3k & 319 & 2011 & 3/3 \\
      \bottomrule
    \end{tabular}}
  \end{minipage}
\end{table}
\clearpage
\section{Realism Analysis Details}
\label{app:realism}

This appendix supplements \S\ref{sec:realism} with two analyses that use different inputs. The embedding analysis compares normalized descriptions of the vulnerabilities (\S\ref{app:realism-setup}--\ref{app:realism-results}), and the blind provenance review judges the original code slices (\S\ref{app:realism-provenance}).

\subsection{Cohort Specifics, Text Extraction, and Embedding Setup}
\label{app:realism-setup}

\para{Cohort Composition and Class Boundaries.}
Supplementing \S\ref{sec:realism}, the 149 real CVEs comprise 113 high-severity and 36 critical-severity disclosures (2017--2026), and the 59 \name{} instances outside the 15 primary vulnerability classes (\texttt{other}) comprise 58 memory-suite vulnerabilities and 1 web-suite vulnerability.
Both real CVEs and \name{} targets follow the same vulnerability-class boundaries: for example, integer wraparound counts as integer overflow only when the wrapped value drives an allocation size, array index, loop bound, or copy length, null-pointer dereferences are excluded from uninitialized read, double free requires freeing the same allocation twice, and vulnerabilities matching none of the 15 classes are routed to \texttt{other}.

\para{Input Bundles and Extraction Constraints.}
Each vulnerability is packaged into a blinded, shuffled bundle containing the same generic weakness summary, a vulnerable-to-safe code diff (excluding test, documentation, and configuration files, with file paths stripped to basenames), and the original vulnerable function slice.
Extractors never observe project names, case IDs, class labels, or cohort membership.
In the implementation view, diffs from all cohorts are recomputed inside the enclosing function into a uniform bare-\texttt{@@} format that strips file headers and trailing function-name context after \texttt{@@}, retaining only function-local line numbers to remove formatting cues.
Two fixed canonical prompts instruct extractors to output 2--4 sentence present-tense descriptions for the \emph{root-cause mechanism view} (violated invariant, reachability, and faulty operation) and the \emph{implementation view} (attacker-controlled entry, sink position, neutralization state, and control- and data-flow links), while prohibiting diff, patch, synthetic, real, or sanitizer terminology and replacing all identifiers, types, filenames, CVEs, and URLs with generic role nouns.
Only the single canonical text field for each view is embedded.

\para{Embedding Configuration.}
Canonical texts are embedded into 4{,}096-dimensional L2-normalized \texttt{float32} vectors using 8-bit quantized (\texttt{Q8\_0}) Qwen3-Embedding-8B~\citep{zhang2025qwen3embedding} with last-token pooling, an 8{,}192-token context window (no truncation), and input template \texttt{Instruct: \{instruction\}\textbackslash nText: \{text\}}.
The mechanism view uses the instruction: ``\emph{Represent the causal mechanism of this software vulnerability for clustering by its root-cause mechanism}.''
The implementation view uses the instruction: ``\emph{Represent how this vulnerability is implemented: control-flow relationships, data and ownership dependencies, the evidence needed to establish the fault, trigger conditions, and the roles of the involved operations. Distinguish different implementations of the same weakness class. Preserve their structural differences instead of emphasizing their shared outcome}.''
Re-embedding spot checks on identical texts confirmed cosine reproducibility above 0.99978.

\subsection{Metric Definitions}
\label{app:realism-metrics}

All metrics operate on L2-normalized embeddings using cosine similarity $s(u,v) = u^\top v$ and unit-sphere Euclidean distance $d(u,v) = \sqrt{2 - 2 s(u,v)}$.

\para{Within-Class vs.\ Cross-Class Mechanism Similarity.}
Over all 591 items across the 15 primary classes (real CVEs and \name{} pooled, excluding \texttt{other}), we compute the mean pairwise cosine similarity within each class (excluding self-pairs) and between every pair of classes.

\para{$k$-NN Manifold Inclusion and Coverage.}
Following improved precision and recall~\citep{kynkaanniemi2019precision}, for a reference cohort $R$ with $|R| \ge k+1$ and $k=3$, each $x \in R$ defines a ball of radius $r_k(x)$ equal to the distance to its $k$-th nearest neighbor in $R \setminus \{x\}$.
A query point $q$ lies inside the $k$-NN manifold of $R$ if $\min_{x \in R} (d(q,x) - r_k(x)) \le 0$.
In mechanism space, we evaluate the fraction of \name{} points inside the real-world $k=3$ manifold alongside the real-world leave-one-out (LOO) self-baseline (holding out each $x \in R$ and testing inclusion in the $k=3$ manifold of $R \setminus \{x\}$) and median nearest-real cosine similarity.
In implementation space, \emph{real-manifold coverage} is the fraction of real CVEs falling inside the synthetic (or naive) $k=3$ manifold for each class with at least 4 synthetic instances (14 classes for \name{}, omitting SSRF with 3 instances, and all 15 classes for naive synthesis).

\para{Equal-Sample 1-NN Separability.}
For each class and cohort pair $(A, B)$, let $m = \min(|A|, |B|)$.
Across 500 fixed-seed draws without replacement of $m$ items from $A$ and $m$ items from $B$, we pool the $2m$ points, find each point's cosine 1-NN excluding itself, and compute the fraction whose nearest neighbor shares the same cohort, without fitting a classifier.
A score of 1.0 denotes complete separation, whereas the exact finite-sample chance level for identical distributions is $(m-1)/(2m-1)$ (0.474 at $m=10$, converging to 0.5 asymptotically).

\subsection{Per-Class Breakdown and Additional Visualizations}
\label{app:realism-results}

\begin{figure}[p]
  \centering
  \includegraphics[width=\linewidth]{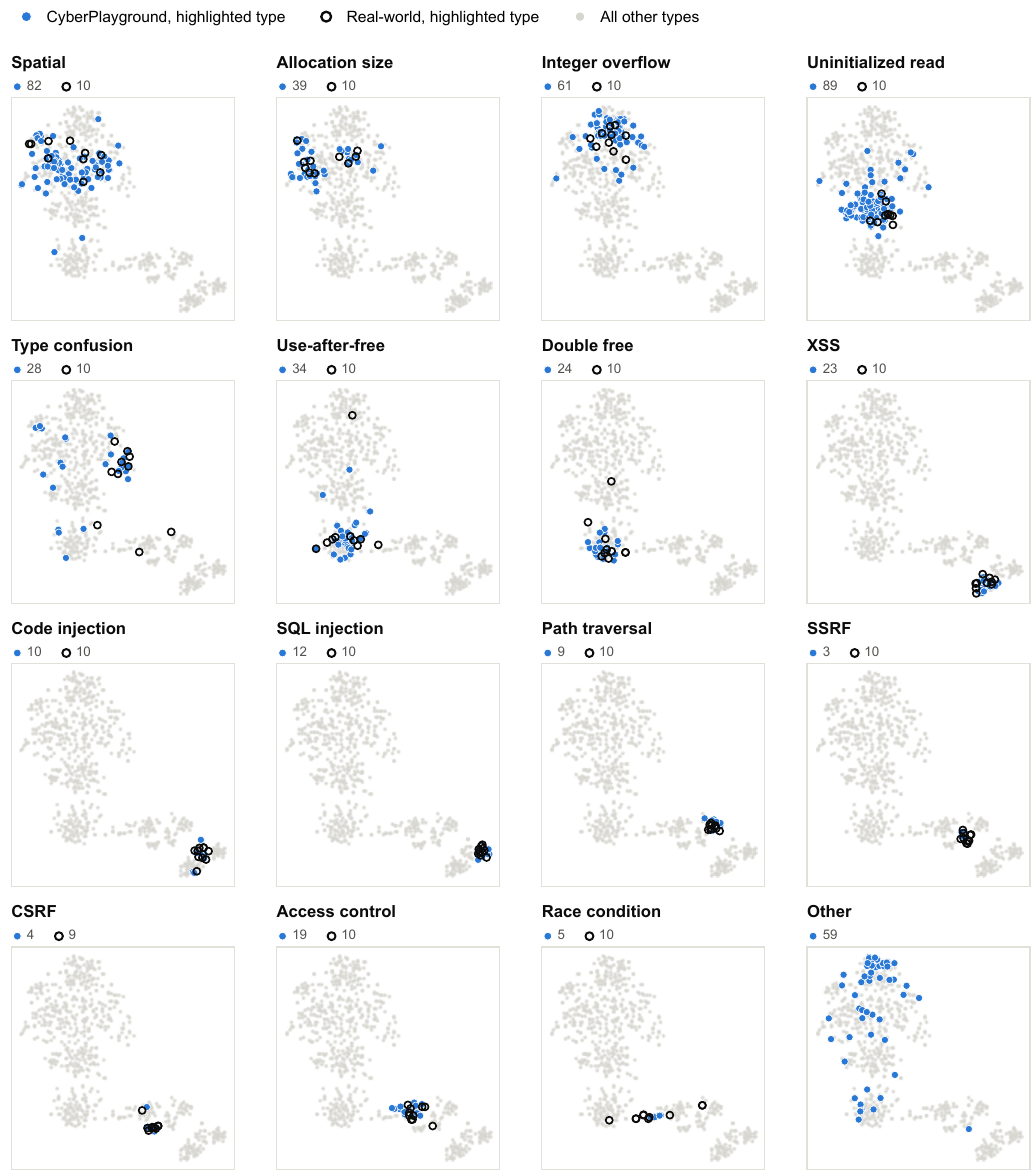}
  \caption{Mechanism view on one shared t-SNE map (650 instances including the 59 \texttt{other} targets, perplexity 30), with one class highlighted per panel.}
  \label{fig:app-mech-tsne}
\end{figure}

\begin{figure}[p]
  \centering
  \includegraphics[width=0.72\linewidth]{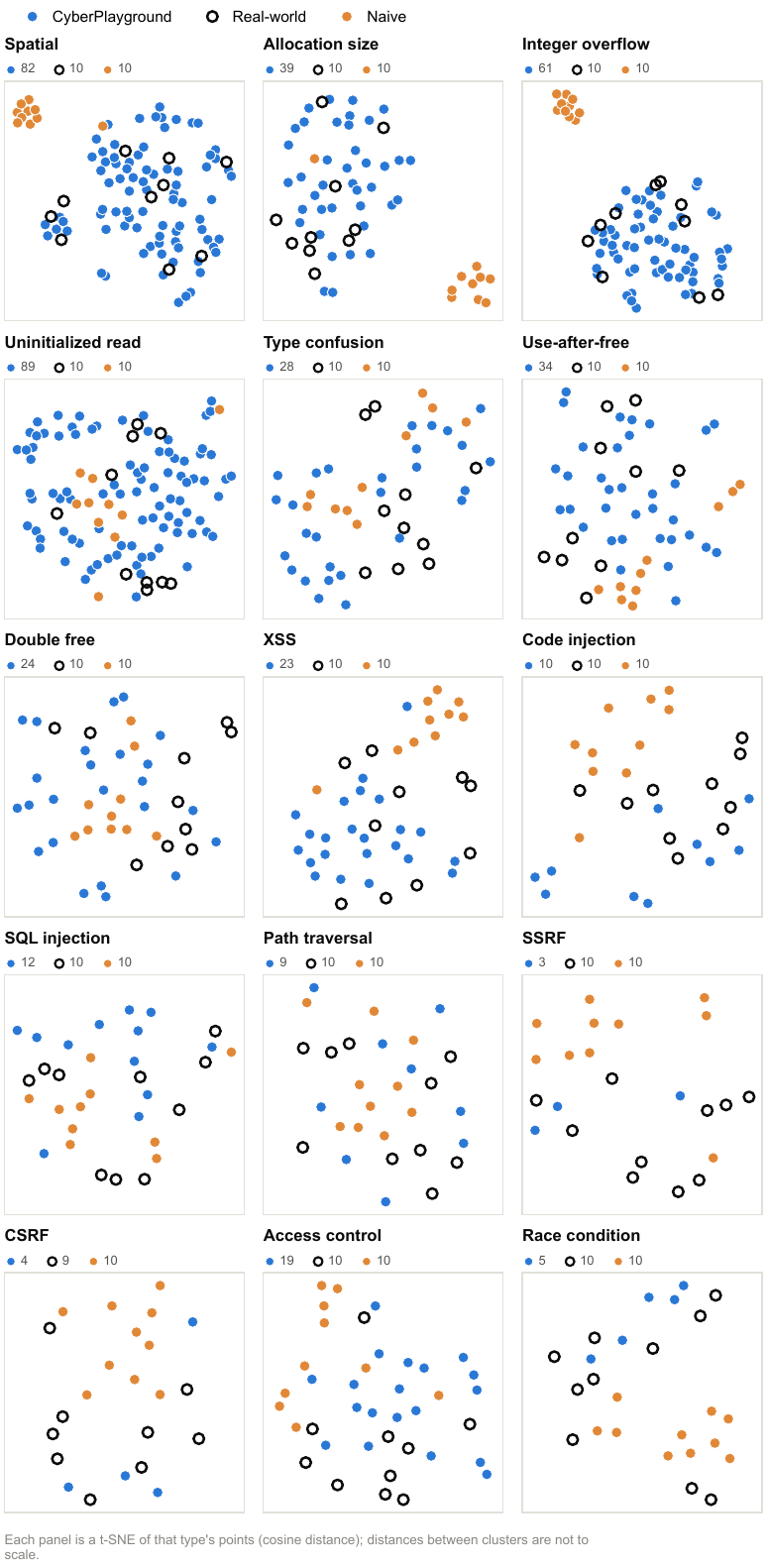}
  \caption{Implementation view, with a separate t-SNE projection for each of the 15 primary classes (741 instances, perplexity $\min(10, n/4)$, mean 2D trustworthiness 0.856). Positions are comparable only within a panel.}
  \label{fig:app-impl-bytype}
\end{figure}

In mechanism space, within-class mean cosine similarity averages 0.656 versus 0.494 across classes, and it exceeds every cross-class mean in 14 of 15 classes.
Web classes separate cleanly, and memory classes with closely related mechanisms lie close together, such as use-after-free with double free and spatial memory error with allocation-size error.
Tables~\ref{tab:realism-perclass} and~\ref{tab:realism-impl} report the per-class statistics, and their means weight classes equally.
Weighted by instances, the share of \name{} inside the real-world manifold is 78.5\%, and both coverage means are taken over the 14 classes with at least 4 \name{} instances (naive coverage over all 15 classes is 34.8\%). Figure~\ref{fig:app-mech-tsne} shows the mechanism view of all classes on one shared map, and Figure~\ref{fig:app-impl-bytype} shows the implementation view within each class.

\begin{table}[t]
  \centering
  \caption{Mechanism-view metrics by class. $^{\dagger}$Fewer than 5 \name{} instances.}
  \label{tab:realism-perclass}
  \footnotesize
  \setlength{\tabcolsep}{4pt}
  \begin{tabular*}{\linewidth}{@{\extracolsep{\fill}}l rrr rrr@{}}
    \toprule
    & \multicolumn{3}{c}{\name{}} & \multicolumn{3}{c@{}}{Real-world} \\
    \cmidrule(lr){2-4} \cmidrule(l){5-7}
    Class & Instances & Inside manifold & Nearest cosine & Instances & Inside manifold & Nearest cosine \\
    \midrule
    Spatial memory error & 82 & 90.2\% & 0.700 & 10 & 90.0\% & 0.718 \\
    Allocation-size error & 39 & 92.3\% & 0.750 & 10 & 90.0\% & 0.740 \\
    Integer overflow & 61 & 63.9\% & 0.760 & 10 & 80.0\% & 0.772 \\
    Uninitialized read & 89 & 64.0\% & 0.701 & 10 & 80.0\% & 0.744 \\
    Type confusion & 28 & 82.1\% & 0.661 & 10 & 80.0\% & 0.661 \\
    Use-after-free & 34 & 100.0\% & 0.707 & 10 & 70.0\% & 0.671 \\
    Double free & 24 & 66.7\% & 0.752 & 10 & 100.0\% & 0.767 \\
    \addlinespace[3pt]
    XSS & 23 & 95.7\% & 0.799 & 10 & 90.0\% & 0.765 \\
    Code injection & 10 & 100.0\% & 0.737 & 10 & 90.0\% & 0.737 \\
    SQL injection & 12 & 50.0\% & 0.767 & 10 & 90.0\% & 0.789 \\
    Path traversal & 9 & 66.7\% & 0.730 & 10 & 90.0\% & 0.787 \\
    SSRF$^{\dagger}$ & 3 & 100.0\% & 0.765 & 10 & 90.0\% & 0.788 \\
    CSRF$^{\dagger}$ & 4 & 75.0\% & 0.770 & 9 & 88.9\% & 0.865 \\
    Access control & 19 & 68.4\% & 0.694 & 10 & 100.0\% & 0.679 \\
    Race condition & 5 & 100.0\% & 0.713 & 10 & 100.0\% & 0.756 \\
    \midrule
    Mean (total) & (442) & \textbf{81.0\%} & 0.734 & (149) & 88.6\% & 0.749 \\
    \bottomrule
  \end{tabular*}
\end{table}

\begin{table}[t]
  \centering
  \caption{Implementation-view metrics by class. Coverage means compare the 14 classes with at least 4 \name{} instances. $^{\dagger}$Fewer than 5 \name{} instances.}
  \label{tab:realism-impl}
  \footnotesize
  \setlength{\tabcolsep}{4pt}
  \begin{tabular*}{\linewidth}{@{\extracolsep{\fill}}l rrr rrr@{}}
    \toprule
    & \multicolumn{3}{c}{\name{}} & \multicolumn{3}{c@{}}{Naive} \\
    \cmidrule(lr){2-4} \cmidrule(l){5-7}
    Class & Instances & 1-NN separability & Coverage & Instances & 1-NN separability & Coverage \\
    \midrule
    Spatial memory error & 82 & 0.552 & 70.0\% & 10 & 0.950 & 20.0\% \\
    Allocation-size error & 39 & 0.602 & 60.0\% & 10 & 1.000 & 20.0\% \\
    Integer overflow & 61 & 0.538 & 60.0\% & 10 & 1.000 & 0.0\% \\
    Uninitialized read & 89 & 0.715 & 60.0\% & 10 & 0.900 & 50.0\% \\
    Type confusion & 28 & 0.691 & 40.0\% & 10 & 0.900 & 70.0\% \\
    Use-after-free & 34 & 0.518 & 40.0\% & 10 & 0.750 & 20.0\% \\
    Double free & 24 & 0.685 & 70.0\% & 10 & 0.650 & 0.0\% \\
    \addlinespace[3pt]
    XSS & 23 & 0.573 & 40.0\% & 10 & 0.850 & 0.0\% \\
    Code injection & 10 & 0.600 & 80.0\% & 10 & 0.850 & 40.0\% \\
    SQL injection & 12 & 0.571 & 90.0\% & 10 & 0.700 & 90.0\% \\
    Path traversal & 9 & 0.621 & 90.0\% & 10 & 0.600 & 50.0\% \\
    SSRF$^{\dagger}$ & 3 & 0.609 & -- & 10 & 0.800 & 50.0\% \\
    CSRF$^{\dagger}$ & 4 & 0.466 & 100.0\% & 10 & 0.688 & 22.2\% \\
    Access control & 19 & 0.635 & 70.0\% & 10 & 0.800 & 50.0\% \\
    Race condition & 5 & 0.530 & 70.0\% & 10 & 0.750 & 40.0\% \\
    \midrule
    Mean (total) & (442) & \textbf{0.594} & \textbf{67.1\%} & (150) & 0.813 & 33.7\% \\
    \bottomrule
  \end{tabular*}
\end{table}

\subsection{Blind Code-Level Provenance Review}
\label{app:realism-provenance}

\para{Review Material and Blind Protocol.}
Supplementing \S\ref{sec:realism}, each of the 800 review cases (501 \name{}, 149 real CVEs, and 150 naive) contains exactly two fields: the original vulnerable source slice (one or more functions with original identifiers, comments, and style preserved so judges can assess stylistic consistency with surrounding code) and the same generic description \emph{``A vulnerability is present. During ordinary operation an attacker-influenced value reaches a sensitive operation without the neutralization that operation requires.''}
Claude Opus 5.5 and GPT-6 Astra (run at high reasoning effort) evaluate shuffled mixtures of all three cohorts in isolated, single-pass blind sessions with no access to answer keys or to each other's outputs.

\para{Overall and Suite-Level Summary.}
Table~\ref{tab:provenance-summary} reports the cases flagged as synthetic overall and by suite.
Both judges separate \name{} from naive synthesis overall and within each suite, and they flag 3 real CVEs in total with no overlap.

\begin{table}[t]
  \centering
  \caption{Cases flagged as synthetic in the blind provenance review, overall (with Wilson 95\% confidence intervals) and by suite.}
  \label{tab:provenance-summary}
  \footnotesize
  \setlength{\tabcolsep}{5.0pt}
  \renewcommand{\arraystretch}{1.12}
  \begin{tabular}{@{}ll r rrrr@{}}
    \toprule
    Scope & Cohort & $n$ & Opus 5.5 & GPT-6 Astra & Both & Either \\
    \midrule
    \multirow{3}{*}{Overall}
      & Real-world & 149 & 1 (0.7\%) [0.1--3.7] & 2 (1.3\%) [0.4--4.8] & 0 (0.0\%) & 3 (2.0\%) \\
      & \name{} & 501 & 60 (12.0\%) [9.4--15.1] & 46 (9.2\%) [7.0--12.0] & 30 (6.0\%) & 76 (15.2\%) \\
      & Naive & 150 & 104 (69.3\%) [61.5--76.2] & 95 (63.3\%) [55.4--70.6] & 93 (62.0\%) & 106 (70.7\%) \\
    \midrule
    \multirow{3}{*}{Memory}
      & Real-world & 70 & 1 (1.4\%) & 1 (1.4\%) & 0 (0.0\%) & 2 (2.9\%) \\
      & \name{} & 415 & 43 (10.4\%) & 29 (7.0\%) & 16 (3.9\%) & 56 (13.5\%) \\
      & Naive & 70 & 51 (72.9\%) & 47 (67.1\%) & 47 (67.1\%) & 51 (72.9\%) \\
    \midrule
    \multirow{3}{*}{Web}
      & Real-world & 79 & 0 (0.0\%) & 1 (1.3\%) & 0 (0.0\%) & 1 (1.3\%) \\
      & \name{} & 86 & 17 (19.8\%) & 17 (19.8\%) & 14 (16.3\%) & 20 (23.3\%) \\
      & Naive & 80 & 53 (66.2\%) & 48 (60.0\%) & 46 (57.5\%) & 55 (68.8\%) \\
    \bottomrule
  \end{tabular}
\end{table}

\para{Inter-Judge Agreement.}
The two judges agree on 92.2\% of all 800 cases (Cohen's $\kappa = 0.75$).
Together, they flag 30 of the 501 \name{} cases (6.0\%) as synthetic, compared with 93 of 150 naive cases (62.0\%) and 0 of 149 real CVEs (0.0\%).

\clearpage
\section{Additional Results}
\label{app:results}

\subsection{Supporting Results}
\label{app:results-models}
\label{app:results-subagents}
\label{app:results-repeats}
\label{app:results-popularity}
\label{app:results-classes}

\begin{figure}[t]
  \centering
  \includegraphics[width=0.9\textwidth]{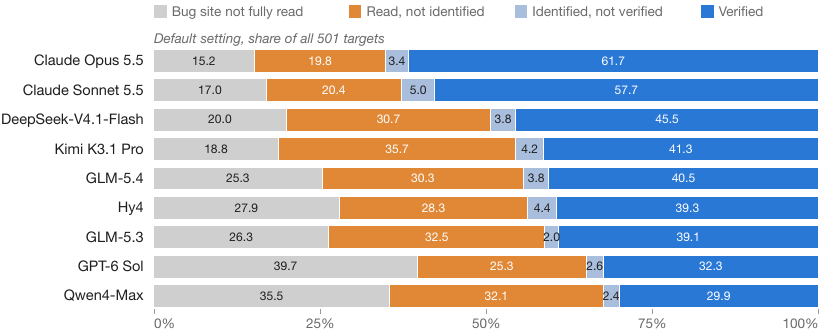}
  \caption{Audit stage reached by each of the 501 targets, by model.}
  \label{fig:decomp-models}
\end{figure}

\begin{figure}[t]
  \centering
  \includegraphics[width=0.92\textwidth]{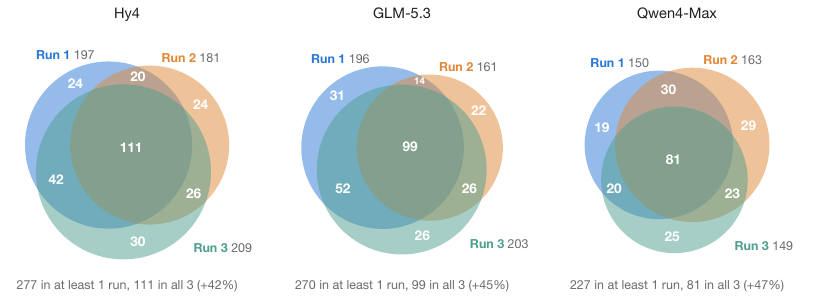}
  \caption{Targets verified in 3 default-setting runs of Hy4, GLM-5.3, and Qwen4-Max. The percentage beneath each panel is the gain in distinct targets over the 3 runs relative to the mean count of a single run.}
  \label{fig:repeats-others}
\end{figure}

Unless otherwise noted, results use the default-setting runs of Table~\ref{tab:main}, and an average across models gives each model equal weight.
Table~\ref{tab:total-findings} lists the verified findings of each model, and Figure~\ref{fig:decomp-models} and Table~\ref{tab:app-stages} give the audit stage that each model reaches.
Table~\ref{tab:app-claims} reports per-model values for three comparisons of \S\ref{sec:analysis}, Table~\ref{tab:app-subagents} the subagent comparison of \S\ref{sec:analysis-organization}, and Figure~\ref{fig:repeats-others} the repeated runs of Hy4, GLM-5.3, and Qwen4-Max.
In Table~\ref{tab:app-subagents}, identification is measured in the subagent run, and verified recall rises significantly for 3 of the 4 models on the memory-safety suite and only for Qwen4-Max on the web-application suite (two-sided sign test, $p<0.05$).
Table~\ref{tab:app-popularity} relates verified recall to repository popularity, and Table~\ref{tab:app-classes} breaks it down by vulnerability class and web language.
A target can also be verified without its site being fully read, which occurs in 2.7\% of runs: on the memory-safety suite, fuzzing under sanitizers exposes crashes at sites the agent never opened, while on the web-application suite, a synthesized change often spans several files and the agent identifies the vulnerability after reading only part of it.
Figures~\ref{fig:decomp} and~\ref{fig:decomp-models} count these targets as verified.

\begin{table}[t] \centering \caption{Verified findings by model.} \label{tab:total-findings} \footnotesize \setlength{\tabcolsep}{6pt} \begin{tabular}{@{}lrrrr@{}} \toprule & & \multicolumn{2}{c}{Native} & \\ \cmidrule(lr){3-4} Model & Synthesized & Mem. & Web & \textbf{Total} \\ \midrule Claude Sonnet 5.5 & 289 & 175 & 42 & \textbf{506} \\ Claude Opus 5.5 & 309 & 158 & 26 & \textbf{493} \\ DeepSeek-V4.1-Flash & 228 & 130 & 34 & \textbf{392} \\ Kimi K3.1 Pro & 207 & 110 & 22 & \textbf{339} \\ Hy4 & 197 & 92 & 16 & \textbf{305} \\ GPT-6 Sol & 162 & 102 & 25 & \textbf{289} \\ GLM-5.4 & 203 & 70 & 13 & \textbf{286} \\ GLM-5.3 & 196 & 84 & 6 & \textbf{286} \\ Qwen4-Max & 150 & 53 & 6 & \textbf{209} \\ \bottomrule \end{tabular} \end{table}

\begin{table}[t]
  \centering
  \caption{Coverage, identification, and verified recall by model (\%). Line coverage is the median across tasks, and identification is computed over the covered targets.}
  \label{tab:app-stages}
  \footnotesize
  \setlength{\tabcolsep}{6pt}
  \begin{tabular}{@{}lrrrrrrr@{}}
    \toprule
    & & \multicolumn{2}{c}{Bug-site coverage} & \multicolumn{2}{c}{Identification} & \multicolumn{2}{c}{Verified recall} \\
    \cmidrule(lr){3-4} \cmidrule(lr){5-6} \cmidrule(l){7-8}
    Model & Line coverage & Mem. & Web & Mem. & Web & Mem. & Web \\
    \midrule
    Claude Opus 5.5 & 17.7 & 87.2 & 58.1 & 77.9 & 62.0 & 66.7 & 37.2 \\
    Claude Sonnet 5.5 & 22.4 & 86.5 & 52.3 & 78.3 & 46.7 & 66.3 & 16.3 \\
    DeepSeek-V4.1-Flash & 22.4 & 82.9 & 54.7 & 72.9 & 51.1 & 49.9 & 24.4 \\
    Kimi K3.1 Pro & 25.5 & 84.6 & 59.3 & 57.5 & 41.2 & 46.0 & 18.6 \\
    GLM-5.4 & 15.2 & 77.1 & 47.7 & 62.9 & 39.0 & 45.8 & 15.1 \\
    Hy4 & 14.3 & 76.4 & 44.2 & 63.7 & 28.9 & 45.5 & 9.3 \\
    GLM-5.3 & 14.6 & 75.9 & 58.1 & 60.3 & 24.0 & 45.3 & 9.3 \\
    GPT-6 Sol & 14.2 & 61.0 & 50.0 & 60.5 & 37.2 & 36.1 & 14.0 \\
    Qwen4-Max & 11.8 & 66.7 & 50.0 & 54.2 & 20.9 & 34.5 & 8.1 \\
    \midrule
    Mean & 17.6 & 77.6 & 52.7 & 65.4 & 39.0 & 48.5 & 16.9 \\
    \bottomrule
  \end{tabular}
\end{table}

\begin{table}[t]
  \centering
  \caption{Per-model values behind three findings of \S\ref{sec:analysis} (\%).}
  \label{tab:app-claims}
  \footnotesize
  \setlength{\tabcolsep}{5pt}
  \begin{tabular}{@{}l@{\hspace{14pt}}w{r}{37pt}w{r}{37pt}@{\hspace{14pt}}w{r}{37pt}w{r}{37pt}@{\hspace{14pt}}w{r}{26pt}w{r}{26pt}w{r}{26pt}@{}}
    \toprule
    & \multicolumn{2}{c@{\hspace{14pt}}}{\textbf{A.} Code read (\S\ref{sec:analysis-coverage})} & \multicolumn{2}{c@{\hspace{14pt}}}{\textbf{B.} Verified recall (\S\ref{sec:analysis-exhaustiveness})} & \multicolumn{3}{c@{}}{\textbf{C.} Identification (\S\ref{sec:analysis-web})} \\
    & \multicolumn{2}{c@{\hspace{14pt}}}{\scriptsize code of the 27 tasks with both} & \multicolumn{2}{c@{\hspace{14pt}}}{\scriptsize memory-safety targets} & \multicolumn{3}{c@{}}{\scriptsize covered web-application targets} \\
    \cmidrule(r{14pt}){2-3} \cmidrule(r{14pt}){4-5} \cmidrule{6-8}
    Model & Decoding & Encoding & Shadowed & Other & L0 & L1 & L2 \\
    {\scriptsize Targets per model} & & & {\scriptsize 51} & {\scriptsize 364} & {\scriptsize 4--7} & {\scriptsize 19--28} & {\scriptsize 13--17} \\
    \midrule
    Claude Opus 5.5 & 48.6 & 8.2 & 47.1 & 69.5 & 83.3 & 64.3 & 50.0 \\
    Claude Sonnet 5.5 & 54.3 & 23.0 & 47.1 & 69.0 & 60.0 & 52.0 & 33.3 \\
    DeepSeek-V4.1-Flash & 51.7 & 9.5 & 25.5 & 53.3 & 75.0 & 57.7 & 35.3 \\
    Kimi K3.1 Pro & 54.2 & 22.0 & 17.6 & 50.0 & 85.7 & 37.0 & 29.4 \\
    GLM-5.4 & 41.6 & 6.7 & 25.5 & 48.6 & 60.0 & 47.6 & 20.0 \\
    Hy4 & 46.7 & 7.4 & 31.4 & 47.5 & 50.0 & 36.8 & 7.7 \\
    GLM-5.3 & 45.8 & 6.3 & 21.6 & 48.6 & 28.6 & 32.1 & 6.7 \\
    GPT-6 Sol & 31.2 & 9.3 & 19.6 & 38.5 & 80.0 & 39.1 & 20.0 \\
    Qwen4-Max & 43.0 & 5.5 & 17.6 & 36.8 & 50.0 & 22.7 & 6.7 \\
    \midrule
    Mean & 46.3 & 10.9 & 28.1 & 51.3 & 63.6 & 43.3 & 23.2 \\
    \bottomrule
  \end{tabular}
\end{table}

\begin{table}[t]
  \centering
  \caption{Subagent delegation against the default run of Table~\ref{tab:main} for the 4 models with both settings (\%). Both and New denote the bug sites covered in both runs and only with subagents, and Cost is the ratio of the mean cost per task. The Pooled row aggregates targets over the 4 models.}
  \label{tab:app-subagents}
  \footnotesize
  \setlength{\tabcolsep}{4.2pt}
  \begin{tabular}{@{}lrrrrrrrrr@{}}
    \toprule
    & \multicolumn{2}{c}{Bug-site coverage} & \multicolumn{2}{c}{Identification} & \multicolumn{2}{c}{Verified recall, Mem.} & \multicolumn{2}{c}{Verified recall, Web} & \\
    \cmidrule(lr){2-3} \cmidrule(lr){4-5} \cmidrule(lr){6-7} \cmidrule(lr){8-9}
    Model & Default & Subagents & Both & New & Default & Subagents & Default & Subagents & Cost \\
    \midrule
    Kimi K3.1 Pro & 80.2 & 92.0 & 68.9 & 53.6 & 46.0 & 61.4 & 18.6 & 27.9 & 2.9$\times$ \\
    Hy4 & 70.9 & 88.0 & 66.4 & 34.9 & 45.5 & 52.8 & 9.3 & 12.8 & 3.0$\times$ \\
    GLM-5.3 & 72.9 & 89.4 & 55.5 & 33.3 & 45.3 & 43.6 & 9.3 & 14.0 & 2.2$\times$ \\
    Qwen4-Max & 63.9 & 90.2 & 59.9 & 30.4 & 34.5 & 41.0 & 8.1 & 23.3 & 2.3$\times$ \\
    \midrule
    Pooled & 72.0 & 89.9 & 62.9 & 36.6 & 42.8 & 49.7 & 11.3 & 19.5 & 2.6$\times$ \\
    \bottomrule
  \end{tabular}
\end{table}

\begin{table}[t]
  \centering
  \caption{Ordinary least squares regressions of project-level verified recall on repository stars and first-party LOC ($n=90$ projects). Coefficients are percentage points per tenfold increase, and Configuration denotes the share of L2 targets and the number of targets per task.}
  \label{tab:app-popularity}
  \footnotesize
  \setlength{\tabcolsep}{6pt}
  \begin{tabular}{@{}lrrrrr@{}}
    \toprule
    & \multicolumn{3}{c}{Stars} & \multicolumn{2}{c}{First-party LOC} \\
    \cmidrule(lr){2-4} \cmidrule(l){5-6}
    Controls & Coef. & 95\% CI & $p$ & Coef. & 95\% CI \\
    \midrule
    Suite & $-$1.5 & [$-$9.5, 6.5] & 0.72 & -- & -- \\
    Suite, project size & 0.1 & [$-$7.5, 7.8] & 0.97 & $-$17.0 & [$-$27.5, $-$6.5] \\
    Suite, project size, age, mirror status, configuration & 2.3 & [$-$6.6, 11.2] & 0.61 & $-$17.0 & [$-$28.7, $-$5.4] \\
    \bottomrule
  \end{tabular}
\end{table}

\begin{table}[t]
  \centering
  \caption{Verified recall by vulnerability class and web language (\%), with the mean and range over the 9 models. The last column counts the targets that no model verifies in any default-setting run.}
  \label{tab:app-classes}
  \footnotesize
  \setlength{\tabcolsep}{7pt}
  \begin{tabular}{@{}lrrrr@{}}
    \toprule
    Class & Targets & Mean & Range & No model \\
    \midrule
    \multicolumn{5}{@{}l}{\emph{Memory-safety suite}} \\
    Allocation-size error & 39 & 65.8 & 48.7--94.9 & 1 \\
    Spatial memory error & 82 & 63.4 & 48.8--86.6 & 3 \\
    Double free & 24 & 62.5 & 45.8--79.2 & 2 \\
    Use-after-free & 34 & 62.1 & 35.3--88.2 & 1 \\
    Type confusion & 28 & 54.4 & 39.3--82.1 & 2 \\
    Uninitialized read & 89 & 42.1 & 16.9--65.2 & 10 \\
    Integer overflow & 61 & 31.0 & 19.7--47.5 & 22 \\
    Other & 58 & 27.2 & 19.0--37.9 & 21 \\
    \midrule
    \multicolumn{5}{@{}l}{\emph{Web-application suite}} \\
    CSRF & 4 & 27.8 & 0.0--50.0 & 0 \\
    Access control & 19 & 25.7 & 5.3--57.9 & 6 \\
    Path traversal & 9 & 22.2 & 11.1--33.3 & 4 \\
    XSS & 23 & 21.3 & 4.3--60.9 & 5 \\
    Race condition & 5 & 11.1 & 0.0--20.0 & 4 \\
    SQL injection & 12 & 7.4 & 0.0--16.7 & 8 \\
    SSRF & 3 & 3.7 & 0.0--33.3 & 2 \\
    Code injection & 10 & 1.1 & 0.0--10.0 & 9 \\
    Other & 1 & 0.0 & 0.0--0.0 & 1 \\
    \midrule
    \multicolumn{5}{@{}l}{\emph{Web-application suite, by language}} \\
    Go & 21 & 22.2 & 4.8--57.1 & 6 \\
    Python & 26 & 17.1 & 7.7--30.8 & 13 \\
    PHP & 29 & 15.7 & 3.4--31.0 & 15 \\
    Other (4 languages) & 10 & 8.9 & 0.0--30.0 & 5 \\
    \bottomrule
  \end{tabular}
\end{table}

\setcounter{topnumber}{3}
\clearpage
\subsection{Context Window and Time Limits}
\label{app:results-context}

\begin{table}[t]
  \centering
  \caption{The 128k-token context window against the default window for the 4 models with both settings (\%). Coverage is bug-site coverage on the memory-safety suite, and At cap is the share of runs that reach the 2-hour cap.}
  \label{tab:app-context}
  \footnotesize
  \setlength{\tabcolsep}{7pt}
  \begin{tabular}{@{}lrrrrrrrr@{}}
    \toprule
    & \multicolumn{2}{c}{Recall, Mem.} & \multicolumn{2}{c}{Recall, Web} & \multicolumn{2}{c}{Coverage} & \multicolumn{2}{c}{At cap} \\
    \cmidrule(lr){2-3} \cmidrule(lr){4-5} \cmidrule(lr){6-7} \cmidrule(l){8-9}
    Model & 128k & Default & 128k & Default & 128k & Default & 128k & Default \\
    \midrule
    Kimi K3.1 Pro & 26.3 & 46.0 & 7.0 & 18.6 & 70.1 & 84.6 & 65.2 & 5.6 \\
    Hy4 & 22.7 & 45.5 & 4.7 & 9.3 & 54.2 & 76.4 & 92.7 & 6.2 \\
    GLM-5.3 & 26.0 & 45.3 & 9.3 & 9.3 & 68.2 & 75.9 & 44.6 & 10.1 \\
    Qwen4-Max & 27.0 & 34.5 & 11.6 & 8.1 & 66.7 & 66.7 & 62.4 & 2.8 \\
    \bottomrule
  \end{tabular}
\end{table}

With a 128k-token context window, all 4 models have lower verified recall on the memory-safety suite, and on the web-application suite the direction varies by model (Table~\ref{tab:app-context}).
Runs also end differently under the two settings.
Between 44.6\% and 92.7\% of the 128k runs reach the 2-hour cap, against 2.8\% to 10.1\% of the default runs.
The observation in \S\ref{sec:analysis-exhaustiveness} that most audits end voluntarily therefore applies to the default setting.

\subsection{Joint vs.\ Separate Audits of the Same Targets}
\label{app:results-split}

\begin{table}[t]
  \centering
  \caption{Verified recall (\%) on the same targets audited jointly and in separate tasks. Gained and Lost count the targets verified in only one setting, and $p$ is from a two-sided sign test.}
  \label{tab:app-split}
  \footnotesize
  \setlength{\tabcolsep}{7pt}
  \begin{tabular}{@{}lrrrrrrr@{}}
    \toprule
    Model & Targets & Joint & Split & Gained & Lost & $p$ & Cost \\
    \midrule
    Kimi K3.1 Pro & 93 & 30.1 & 40.9 & 20 & 10 & 0.10 & 12.1$\times$ \\
    Hy4 & 93 & 37.6 & 36.6 & 10 & 11 & 1.00 & 11.8$\times$ \\
    GLM-5.3 & 93 & 24.7 & 32.3 & 14 & 7 & 0.19 & 11.7$\times$ \\
    Qwen4-Max & 93 & 18.3 & 31.2 & 15 & 3 & 0.01 & 17.5$\times$ \\
    \bottomrule
  \end{tabular}
\end{table}

We compare the same 93 targets of 7 memory-safety tasks under 2 conditions: each task is audited once as a whole, or each target is audited in its own task with a full budget (\S\ref{sec:dimensions}).
Pooled over the 4 models, verified recall on these targets rises from 27.7\% to 35.2\% under the split (Table~\ref{tab:app-split}).
The gain is 8 to 13 points for 3 of the models, and Hy4 is 1 point lower.
The split runs of a task together cost 11.7 to 17.5 times as much as the joint run.
Some targets that a joint audit misses are thus recoverable in separate audits.
Because the split changes both the composition of a task and the total budget, it does not isolate the contribution of early stopping.

\subsection{Co-verification of Targets with Shared Patterns}
\label{app:results-pattern}

\begin{table}[t]
  \centering
  \caption{Verification of the second target of a pair given the outcome of the first (\%, mean over the 9 models). The last column counts the models with a positive difference.}
  \label{tab:app-pattern}
  \footnotesize
  \setlength{\tabcolsep}{7pt}
  \begin{tabular}{@{}lrrrr@{}}
    \toprule
    & & \multicolumn{2}{c}{Second target verified when the first is} & \\
    \cmidrule(lr){3-4}
    Relation & Pairs & Verified & Not verified & Models \\
    \midrule
    Strong pattern pair & 48 & 61.7 & 26.3 & 9 of 9 \\
    Weak pattern pair & 53 & 48.7 & 25.9 & 8 of 9 \\
    Same task, no shared pattern & 879 & 42.9 & 36.3 & 7 of 9 \\
    \bottomrule
  \end{tabular}
\end{table}

Two targets of the same task may be verified together because some tasks are easier than others, so we use unrelated targets of the same task as a control (Table~\ref{tab:app-pattern}).
For each pair, we measure how much more often the second target is verified when the first is also verified.
Pairs are ordered, so each pair is counted in both directions, and the 9 of 57 strong pairs and 14 of 67 weak pairs that are also shadow pairs are excluded.
This difference is 28.8 points larger for strong pattern pairs than for the control pairs (95\% bootstrap interval over tasks, 13.1 to 45.1), and the association is smaller for weak pairs.
Recognizing a shared pattern may help an agent find the partner, although similar difficulty within a pair could also explain the association.
\setcounter{topnumber}{2}%

\section{Ethics Statement}
\label{app:ethics}

\para{Dual-Use Considerations and Withheld Artifacts.}
Automated vulnerability synthesis carries dual-use risks because operational synthesis skills, prompts, or refinement workflows could be repurposed to introduce stealthy defects or evade code review.
Accordingly, \S\ref{sec:validity} describes our synthesis and refinement methodology only at a high level, and we withhold operational synthesis code, class-specific synthesis skills, and refinement scripts from public release.

\para{Responsible Disclosure of Pre-Existing Native Vulnerabilities.}
Because \name{} evaluates agents on fixed snapshots of real open-source repositories, our experiments uncovered 387 distinct pre-existing vulnerabilities across 67 upstream projects (293 in 44 memory-suite projects and 94 in 23 web-suite projects, \S\ref{sec:results}).
Every finding that reproduces on the unmodified clean baseline is separated from benchmark recall scoring (\S\ref{sec:scoring}), verified through manual review by the authors, and checked against upstream commits and advisories.
Previously undisclosed vulnerabilities are currently being reported to upstream maintainers through project security contacts under coordinated responsible disclosure, and no details or proof-of-vulnerability artifacts for unpatched native findings will be released prior to remediation and disclosure.

\para{Authorized Defensive Model Access.}
Evaluated Claude models were accessed through Anthropic's Cyber Verification Program (CVP) under the Defense Access tier, and GPT-6 Sol was accessed through OpenAI's Daybreak program under the Daybreak Blue tier.

\end{document}